\pdfoutput=1
\documentclass[reprint,aps,pre,amsmath,amssymb,superscriptaddress,nofootinbib,floatfix,longbibliography]{revtex4-2}
\usepackage{graphicx}
\usepackage{bm}
\usepackage[colorlinks=true,linkcolor=blue,citecolor=blue,urlcolor=blue]{hyperref}

\newcommand{\Tc}{T_c}
\newcommand{\Ntri}{N_{\rm tri}}

\begin{document}

\title{Annealed bonds double the cost of free vortices in the triangular Ising antiferromagnet}

\author{Jeehoon Choi}
\author{Suhwan Yoo}
\author{Chaeyeon Kim}
\author{Hee Young Kwon}
\author{Changyeon Won}
\email{cywon@khu.ac.kr}
\affiliation{Department of Physics, Kyung Hee University, Seoul 02447, Republic of Korea}

\date{\today}

\begin{abstract}
Geometric frustration is usually studied on lattices whose bonds are fixed. We let the triangular Ising antiferromagnet (TAFM) choose its frustrated bonds thermally: each triangle may pair with a neighbor into a lozenge and switch off the bond they share, and triangles left unpaired, which we call frustrated triangles, cost an energy $\mu$. At zero temperature this changes nothing---the ground states, Wannier's entropy, and the $\sqrt3\times\sqrt3$ phase in a field are exactly those of the TAFM---but an isolated defect triangle, a vortex of the TAFM height field, now costs twice as much, because one pairing can hide only one of its equal-spin bonds; neutral clusters of adjacent defects are cheaper. Using Monte Carlo simulations and a Coulomb-gas analysis, we show that this single change controls the finite-temperature physics. The model behaves as a TAFM with the same stiffness and a squared vortex fugacity: the zero-field correlation length grows as $e^{4J/T}$ instead of $e^{2J/T}$ and is the same function of the density of isolated defects in both models, and the field-induced ordering remains a three-state Potts transition but at a higher temperature. This enhancement follows from the known TAFM critical line without adjustable parameters and is predicted to persist down to weak fields. Frustrated triangles far outnumber defects, but they are confined in pairs and carry no vortex charge: they leave the low-temperature susceptibility and field response of the ground-state manifold intact while contributing about half of the heat capacity at the transition. Suppressing them raises the ordering temperature further and opens an extended window of power-law spin correlations below it. Discrete bond selection thus relieves frustration energetically while leaving symmetry and universality unchanged.
\end{abstract}

\maketitle

\section{Introduction}

The triangular Ising antiferromagnet (TAFM) is the textbook example of geometric frustration: three antiparallel-coupled spins on a triangle cannot all be satisfied, and the ground state is macroscopically degenerate, with Wannier's residual entropy $0.3231$ per site~\cite{Wannier1950,Houtappel1950}. The zero-temperature state is critical, with spin correlations decaying as $r^{-1/2}$~\cite{Stephenson1970}, and it maps exactly onto close-packed dimers on the honeycomb lattice and onto a solid-on-solid (height) model described by a Coulomb gas~\cite{BloteHilhorst1982,Nienhuis1984,Nienhuis1987,BloteNightingale1993}. At any $T>0$, thermally excited \emph{defect triangles}, whose three spins are all equal, act as vortices of the height field and cut the correlations off at a length that grows exponentially as $T\to0$~\cite{Yin2000,Jacobsen1997}. In a longitudinal field $0<h<6J$ the model orders into a $\sqrt3\times\sqrt3$ phase that melts through a three-state Potts transition~\cite{Qian2004,Nyckees2023}.

All of this presumes that the bonds are fixed. In real materials the lattice can respond. The best-studied example is the compressible (elastic) TAFM, in which spin--strain coupling relieves the frustration. Chen and Kardar~\cite{ChenKardar1986} and Gu \textit{et al.}~\cite{Gu1996} found a striped phase reached through a strongly first-order transition that breaks both Ising and three-state Potts symmetries. Shokef, Souslov, and Lubensky~\cite{ShokefLubensky2009,Shokef2011} showed how phonon entropy selects straight stripes by order by disorder, with buckled colloidal monolayers as an experimental realization~\cite{Han2008}. A different route replaces the lattice itself by a fluctuating graph: on dynamical triangulations an antiferromagnet can adapt its connectivity and order~\cite{WeigelJohnston2007,Johnston1994}. Quenched site dilution provides yet another way to lift the TAFM degeneracy~\cite{KayaBerker2000}. More recently, bond distortions in the triangular-lattice compounds LnCd$_3$P$_3$ have been described as dimer arrangements on a honeycomb network intertwined with triangular Ising correlations~\cite{LnCd3P3}.

In this paper we study the simplest discrete version of lattice relief that keeps the lattice rigid and planar. Each triangle may pair with one of its three neighbors and switch off the bond they share; the paired triangles form a lozenge, and the set of pairings is a matching of the honeycomb lattice. A triangle left unpaired keeps all three bonds and costs an extra energy $\mu$. The frustrated bonds of a TAFM ground state form a honeycomb dimer covering~\cite{BloteHilhorst1982,Nienhuis1984}; what is new here is that these dimers become an independent annealed field, free to follow the spins, which we interpret as a bond-selective lattice distortion (Sec.~\ref{sec:picture}). The constraint that each triangle loses at most one bond is essential: without it, annealed bond removal merely weakens the TAFM coupling (Sec.~\ref{sec:constraint}). The model can therefore be compared, bond for bond and with the same order parameters, with the fixed-bond TAFM.

Our central result is that annealing the frustrated bonds leaves the ground-state manifold of the TAFM, its stiffness, and its symmetry untouched, but doubles the energy of an isolated defect triangle, from $1$ to $2$ in units of the bond cost, while neutral pairs of adjacent defects cost only $1.5$ times as much (Secs.~\ref{sec:exact} and \ref{sec:mech}). The model is therefore a TAFM whose free-vortex fugacity is squared, and this single change accounts for its finite-temperature behavior. In zero field the correlation length grows as $e^{2/T}$ instead of $e^{1/T}$ and, as the Coulomb gas requires, is the same function of the density of isolated defects in both models (Secs.~\ref{sec:zero} and \ref{sec:mech}). In a field the $\sqrt3\times\sqrt3$ crystallization stays in the three-state Potts class but occurs at a higher temperature. Mapping the annealed model onto the known critical surface of the TAFM reproduces the measured $\Tc$ without adjustable parameters and predicts that the enhancement persists, with a maximum near $20\%$, down to weak fields (Secs.~\ref{sec:field} and \ref{sec:rgline}). The new excitation, a pair of frustrated triangles, is cheap and abundant but confined and free of vortex charge: it carries half of the heat capacity at $\Tc$ (Sec.~\ref{sec:mu}) but leaves the susceptibility and field response of the ground-state manifold intact (Sec.~\ref{sec:chi}). Suppressing it raises $\Tc$ further and opens an extended window of power-law spin correlations, which we interpret as a long crossover toward $Z_3$ order (Sec.~\ref{sec:largemu}). Relieving frustration through discrete bond choice thus changes energy scales without changing symmetry or universality, in contrast with the first-order striped ordering of elastic models.

Section~\ref{sec:model} defines the model, its physical interpretation, and the simulations, and Sec.~\ref{sec:exact} derives its exact limits. Sections~\ref{sec:zero} and \ref{sec:mech} present the zero-field behavior and its mechanism, Secs.~\ref{sec:field} and \ref{sec:mu} the field-induced transition and its dependence on $\mu$, Sec.~\ref{sec:chi} the low-temperature field response and the transition line at small fields, and Sec.~\ref{sec:largemu} the regime of large $\mu$. Section~\ref{sec:disc} discusses the results and their range of validity, and Sec.~\ref{sec:concl} concludes.

\section{Model and methods}
\label{sec:model}

\begin{figure*}[t]
\includegraphics[width=\textwidth]{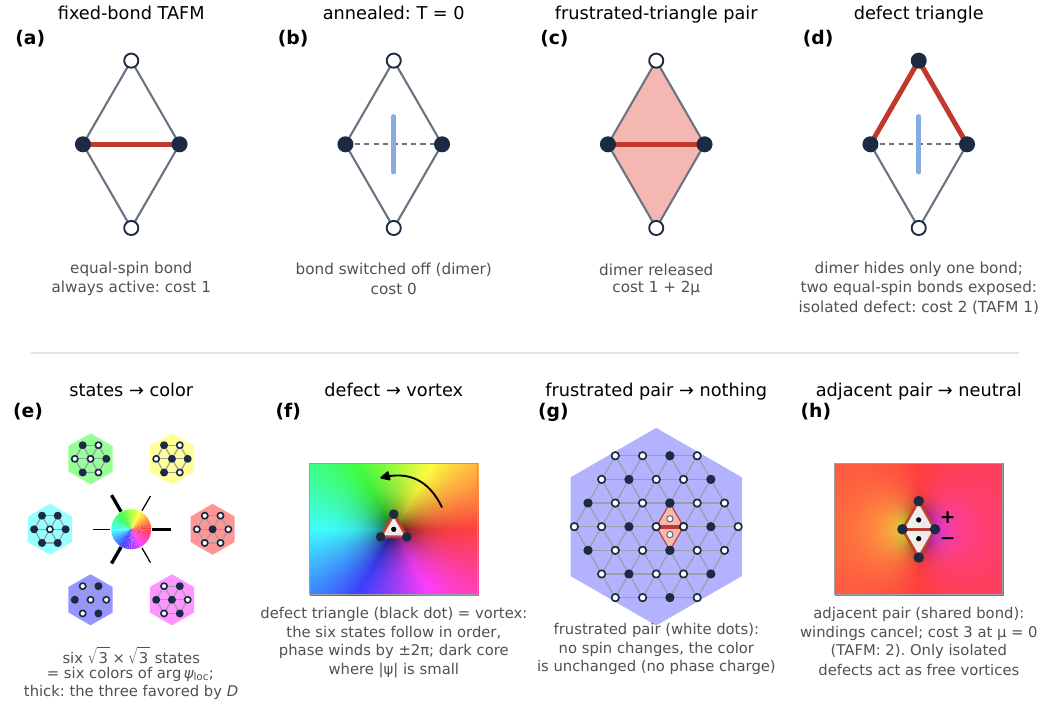}
\caption{Annealed pairing removes the frustrated bond of every triangle at no cost but doubles the cost of an isolated defect (top row); the bottom row shows how these objects appear in the phase snapshots. Energies are in units of the bond cost. Filled and open circles are the two Ising states; red lines are active bonds between equal spins; dashed lines are bonds switched off by a pairing, and the blue segment joining the two paired triangles is the dimer; the pink lozenge in (c) is a pair of unpaired (frustrated) triangles. (a)~In the fixed-bond TAFM every triangle carries one unsatisfied bond. (b)~In the annealed model the pairing switches that bond off, and the lozenge costs nothing. (c)~Releasing a dimer creates a pair of frustrated triangles and exposes the equal-spin bond: cost $1+2\mu$. (d)~A defect triangle has three equal spins, but one pairing can hide only one of its bonds; two equal-spin bonds remain exposed, and an isolated defect costs $2$ instead of $1$. Bottom row: how these objects appear in the coarse-grained snapshots of Figs.~\ref{fig:vortex} and \ref{fig:winsnap}. (e)~The six $\sqrt3\times\sqrt3$ states of the manifold (filled sites: $\sigma=1$) correspond to six values of ${\rm arg}\,\psi_{\rm loc}$ and are drawn as six colors; the field $D$ favors the three with one sublattice in state $1$ (thick ticks). (f)~Around a defect triangle the local state runs through the six states in order, so a defect is a vortex of winding $\pm2\pi$ with a dark core. (g)~A frustrated pair changes no spin; the color is unchanged and the pair carries no phase charge. (h)~Two defects that share a bond are opposite vortices whose windings cancel; at $\mu=0$ such a pair costs $3$ (TAFM: $2$). Only isolated defects act as free vortices.}
\label{fig:mech}
\end{figure*}

\subsection{Definition}

A configuration consists of a matching $M$ of the triangle-adjacency graph (the honeycomb lattice) and an Ising spin $\sigma_i\in\{0,1\}$ on every site of the triangular lattice. Two matched triangles switch off the bond they share; together they form a lozenge. An unmatched triangle, which we call a \emph{frustrated triangle}, keeps all three bonds active; their number $n_{\rm mon}$ is unconstrained. The energy is
\begin{equation}
H=\sum_{\langle ij\rangle\in{\rm active}}\delta(\sigma_i,\sigma_j)+D\,n_1+\mu\,n_{\rm mon},
\label{eq:H}
\end{equation}
where $n_1$ is the number of sites with $\sigma_i=1$, so that $D$ plays the role of a uniform field, and $\mu$ is the cost of an unmatched triangle. We work on $L\times L$ tori with $N_{\rm site}=3L^2$, $\Ntri=6L^2$, and $N_{\rm bond}=9L^2$.

\subsection{Physical picture}
\label{sec:picture}

The matching is a physical degree of freedom, not a drawing of the spin state. We have in mind a bond-selective lattice distortion: each triangle can lengthen one of its three bonds, which weakens the exchange across that bond to zero (a Jahn--Teller- or trimer-type distortion). A lengthened bond belongs to two triangles, so the distortion is geometrically consistent only if both of them choose it; the distorted triangles therefore come in edge-sharing pairs, the lozenges. An undistorted triangle keeps all three bonds, and $\mu$ is its elastic or chemical energy relative to a distorted one. Bond distortions of this dimer type, intertwined with triangular Ising correlations, have been reported in LnCd$_3$P$_3$~\cite{LnCd3P3}.

Because the energy~(\ref{eq:H}) depends on the pair $(\sigma,M)$, one spin configuration has different energies for different matchings, exactly as one spin configuration has different energies on differently distorted lattices in spin--Peierls or magnetoelastic systems. The energy assigned to a matching is not an extra rule: apart from $\mu$, it is simply the TAFM bond energy of the equal-spin bonds that the matching leaves switched on.

\paragraph*{Annealed versus quenched distortions.} Treating the matching as annealed assumes that the distortions rearrange on the time scale of the spins near the ordering temperature. In many crystals Jahn--Teller-type distortions freeze at a structural transition far above the magnetic one, and the opposite, quenched limit then applies. The two limits are physically distinct, which is why the time scale matters. A tiling frozen without frustrated triangles leaves a bipartite active-bond graph; the antiferromagnet on it is unfrustrated, equivalent by a gauge transformation to a ferromagnet on a planar graph, and orders at finite temperature even in zero field. A tiling frozen with frustrated triangles carries quenched random frustration and is closer to a spin glass. The annealed model, in contrast, has no zero-field transition at all (Sec.~\ref{sec:zero}). Our results therefore describe systems in which lattice and spins equilibrate together, such as spin--lattice systems whose structural and magnetic ordering coincide (which requires $\mu$ comparable to the exchange), and artificial or colloidal Ising systems with thermally switchable couplings~\cite{Han2008}.

\subsection{Relation to the TAFM}

With $s_i=2\sigma_i-1=\pm1$ one has $\delta(\sigma_i,\sigma_j)=(1+s_is_j)/2$ and $n_1=\sum_i(1+s_i)/2$, so an active bond between equal spins costs $1$; in the notation $H=J\sum s_is_j-h\sum s_i$ this corresponds to $J=1/2$ and $|h|/J=D$. All temperatures below are quoted in units of the bond cost, so $T/J=2T$. Summing over matchings at fixed spins gives
\begin{align}
Z&=\sum_{\sigma}e^{-\beta H_{\rm TAFM}(\sigma)}\,Z_{\rm MD}(\sigma),\label{eq:Z}\\
Z_{\rm MD}(\sigma)&=\sum_{M}\prod_{d\in M}e^{\beta\delta_d(\sigma)}\prod_{\rm mon}e^{-\beta\mu},\nonumber
\end{align}
where $H_{\rm TAFM}$ has all $9L^2$ bonds active and $Z_{\rm MD}$ is a honeycomb monomer--dimer partition function in which a dimer placed across an equal-spin bond has activity $e^{\beta}$. The model is thus a TAFM coupled to a monomer--dimer gas that preferentially covers its unsatisfied bonds. Integrating out the matching gives every spin configuration a unique weight and effective energy,
\begin{equation}
F_{\rm eff}(\sigma)=H_{\rm TAFM}(\sigma)-T\ln Z_{\rm MD}(\sigma)\;\xrightarrow{T\to0}\;\min_M H(\sigma,M),
\label{eq:Feff}
\end{equation}
so at the level of spins nothing is left to choose: the Monte Carlo simply samples this sum. At low temperature each spin configuration takes the energy of its best matching, and the remaining term is the entropy of the matchings compatible with it. Figure~\ref{fig:mech} shows the elementary configurations.

\paragraph*{Unpaired neighbors.} Snapshots (Fig.~\ref{fig:snap}) contain adjacent frustrated triangles that could have been paired. Pairing two adjacent frustrated triangles changes the energy by $\Delta E=-\delta_b-2\mu$, where $b$ is their shared bond, so two cases arise (Table~\ref{tab:unpaired}). If $b$ joins equal spins, the unpaired state is a thermal excitation of cost $1+2\mu$ and carries the corresponding Boltzmann weight [Fig.~\ref{fig:mech}(c)]. If $b$ joins opposite spins and $\mu=0$, pairing costs nothing, and the two choices are degenerate states that contribute only entropy. In neither case is an energy assigned arbitrarily.

\begin{table}[b]
\caption{Pairing two adjacent frustrated triangles that share the bond $b$.}
\label{tab:unpaired}
\begin{ruledtabular}
\begin{tabular}{lll}
Shared bond $b$ & $\Delta E$ on pairing & Unpaired state is \\
\hline
equal spins & $-1-2\mu$ & excitation, cost $1+2\mu$ \\
opposite spins & $-2\mu$ & degenerate if $\mu=0$ \\
\end{tabular}
\end{ruledtabular}
\end{table}

\subsection{Why the matching constraint matters}
\label{sec:constraint}

The constraint that a triangle can lose at most one bond is the essential ingredient. Suppose instead that every bond could be switched off independently, with weight $z$. The sum over bond states then factorizes,
\begin{align}
Z_{\rm free}&=\sum_{\sigma}\prod_{b}\bigl(e^{-\beta\delta_b(\sigma)}+z\bigr)\propto\sum_{\sigma}e^{-K_{\rm eff}\sum_b\delta_b(\sigma)},\nonumber\\
K_{\rm eff}&=\ln\frac{1+z}{e^{-\beta}+z}<\beta ,
\label{eq:free}
\end{align}
which is a fixed-bond TAFM with a \emph{weaker} coupling. Unconstrained annealed dilution~\cite{Syozi1972} therefore leaves the frustration intact and lowers, rather than raises, the cost of defects. In our model the matching constraint forces the switched-off bonds to follow the frustrated bonds, one per triangle; this removes the frustration energy at $T=0$ and, as shown in Sec.~\ref{sec:mech}, doubles the defect cost at $T>0$.

\subsection{Monte Carlo}

We combine four Metropolis moves (Appendix~\ref{app:alg}): single-spin updates; dimer toggles that pair two adjacent frustrated triangles or unpair a lozenge (the only move that changes $n_{\rm mon}$, by $\pm2$); slides that move a frustrated triangle by one step along the matching; and hexagon (cube) flips that rotate three lozenges around a site together with that site's spin, so that the tiling remains ergodic even when frustrated triangles are rare. For $L\le24$ we use parallel tempering~\cite{Hukushima1996} with four seeds; for $L\ge32$ we use single-temperature runs of $5\times10^5$--$1.1\times10^6$ sweeps started from ordered configurations, discarding the first $10^5$ sweeps. Data are combined by multiple-histogram reweighting~\cite{Ferrenberg1989} over integer energy levels. Errors in parentheses are one standard deviation from block jackknife, enlarged to the seed-to-seed scatter where that is larger. Equilibration criteria are listed in Appendix~\ref{app:equil}. The production runs used a Potts implementation in which a third spin state is suppressed by an energy penalty; Appendix~\ref{app:impl} shows that it reproduces a strictly two-state code within errors. The simulation and analysis codes were written with the assistance of an AI model (Claude, Anthropic); they were validated against the exact limits of Sec.~\ref{sec:exact}, the known TAFM critical line (Sec.~\ref{sec:field}), and the independent two-state implementation.

We use three order parameters. The hub order parameter is $\psi=\sum_k m_k\omega^k$ with $\omega=e^{2\pi i/3}$, where $m_k$ is the fraction of sites on sublattice $k$ whose six bonds are all active. The spin order parameter $\psi_s$, the standard order parameter of the TAFM in a field, is built in the same way from the minority-spin fraction on each sublattice. In zero field we also use the Fourier component $\phi(\mathbf K)$ at the $\sqrt3\times\sqrt3$ wave vector. We use the Binder cumulant~\cite{Binder1981} $U_4=1-\langle|\psi|^4\rangle/(2\langle|\psi|^2\rangle^2)$ and the second-moment correlation length $\xi$.

\section{Exact limits}
\label{sec:exact}

\begin{table}[b]
\caption{Exact limits of the model and their numerical checks (entropy $S$ and energy $E$ per triangle; $s$ is the entropy at $T=\infty$).}
\label{tab:exact}
\begin{ruledtabular}
\begin{tabular}{lll}
Limit & Exact & Check \\
\hline
$T=0$, $D=0$ & $S/\Ntri=0.16153$ & $0.1613$ at $T{=}0.06$ \\
$T=0$, $0<D<6$ & $E/\Ntri=D/6$ & reproduced \\
$T=\infty$ & $n_{\rm mon}/\Ntri=0.399$ & MC: $0.3996(1)$ \\
$T=\infty$ & $s=\tfrac12\ln2+0.582$ & $=0.929$ \\
\end{tabular}
\end{ruledtabular}
\end{table}

\begin{figure*}[t]
\includegraphics[width=\textwidth]{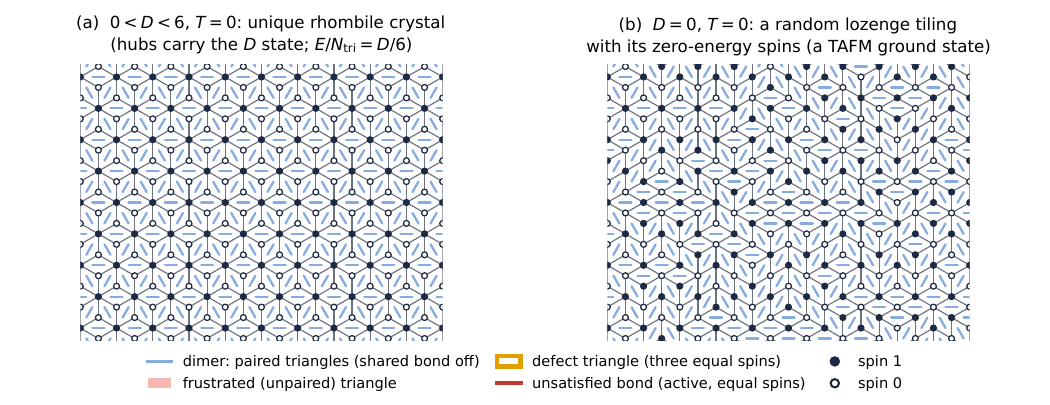}
\caption{The ground states of the annealed model are those of the TAFM, in a field (a) and in zero field (b). Rectangular windows cut from $L=24$ tori. Blue segments are dimers joining paired triangles (the bond they share is switched off and not drawn); thin gray lines are active bonds between opposite spins, so each dimer sits inside a lozenge. (a)~For $0<D<6$ the unique ground state is the rhombile crystal: every site of one sublattice is a hub with six active bonds and carries the state penalized by $D$. (b)~In zero field, an exact ground state: a random lozenge tiling, generated from the rhombile tiling by hexagon flips, carrying its zero-energy two-coloring. There are no frustrated triangles and no unsatisfied bonds, and the spins form a TAFM ground state; the hub order parameter of the full system is $|\psi|^2=6\times10^{-4}$.}
\label{fig:gs}
\end{figure*}

\paragraph*{Zero field.} With Ising spins every triangle contains at least one equal-spin bond. A zero-energy configuration therefore requires that every triangle is paired and that its unique equal-spin bond is exactly the one switched off. Conversely, on a tiling without frustrated triangles the active bonds form a bipartite graph, which always admits a zero-energy two-coloring. Ground states are thus in one-to-one correspondence with TAFM ground states [Fig.~\ref{fig:gs}(b)], and the residual entropy equals Wannier's value, $0.3231$ per site or $0.16153$ per triangle. The model inherits the $T=0$ critical point of the TAFM.

\paragraph*{In a field.} For $D>0$ the active-bond graph of a ground state is bipartite with $9L^2-3L^2=2N_{\rm site}$ edges. Each side of the bipartition has total degree $2N_{\rm site}$, and no site has degree larger than six, so the side carrying the penalized state contains at least $N_{\rm site}/3$ sites. Equality requires every such site to be a \emph{hub} with six active bonds, which fixes the rhombile tiling. Hence $E=DN_{\rm site}/3=D\Ntri/6$, and the ground state is unique up to the choice of hub sublattice. This is the $\sqrt3\times\sqrt3$ (two up, one down) phase of the TAFM in a field, and its stability range $0<D<6$ coincides with $0<h<6J$ [Fig.~\ref{fig:gs}(a)].

\paragraph*{Infinite temperature.} At $\beta=0$ the matchings are uniformly weighted; integrating $\langle n_{\rm dimer}\rangle$ over the dimer fugacity gives $\ln\mathcal M/\Ntri=0.582$ and a frustrated fraction of $0.399$. Adding the spin entropy $\ln2$ per site, i.e.\ $\tfrac12\ln2$ per triangle, gives $s(\infty)/\Ntri=0.929$. Thermodynamic integration of the measured energy from $T=\infty$ down to $T=0.06$ ($L=12$) recovers $S/\Ntri=0.1613$ at $D=0$, within $0.2\%$ of the exact $T=0$ value $0.1615$, and $S\to0$ for $D>0$ (Table~\ref{tab:exact}).

\section{Zero field: no transition, but longer correlations}
\label{sec:zero}

In zero field ($D=0$) we find no finite-temperature transition for $L=8$--$32$ and $T\ge0.34$ (parallel tempering, four seeds). The heat-capacity maximum, $C_{\max}/\Ntri\approx0.64$ at $T\approx0.55$, does not grow from $L=8$ to $32$ (it decreases from $0.647$ to $0.636$), so it marks a crossover. Neither $\xi/L$ nor the Binder cumulant of $\phi(\mathbf K)$ shows a crossing anywhere in $0.33\le T\le1.0$. In particular, the Ising transition of a fixed dice lattice ($T_c=1.2027$ in our units~\cite{Syozi1972}), which one might expect from the rhombile tiling, does not occur: near $T=1$ about $31\%$ of the triangles are frustrated and the tiling is far from crystalline.

\begin{figure*}[t]
\includegraphics[width=\textwidth]{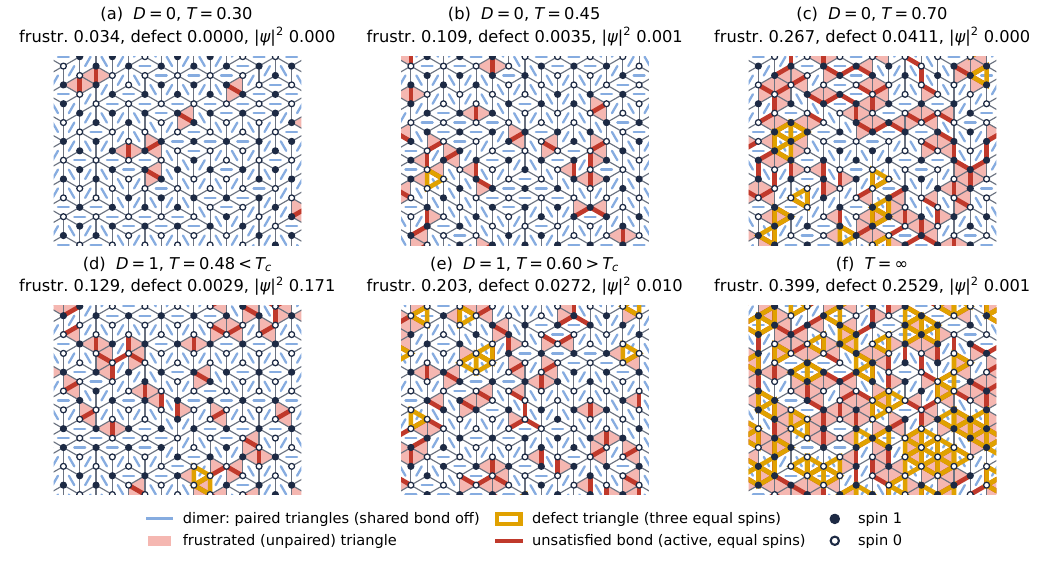}
\caption{Frustrated triangles appear first as bound pairs and defect triangles only at higher temperature; in a field, $\sqrt3\times\sqrt3$ order survives abundant frustrated triangles. Monte Carlo snapshots (rectangular windows of $L=24$ tori, $\mu=0$; symbols as in Fig.~\ref{fig:gs}), each a single equilibrium configuration after $6\times10^4$ sweeps [started from an exact ground state and heated to $T$ in (a)--(c), so that no defect pairs remain trapped by cooling; started from random spins in (d)--(f)]. Red lines and pink triangles are thermal excitations, absent in the ground states of Fig.~\ref{fig:gs}. Titles give the frustrated-triangle and defect-triangle fractions and the hub order parameter of the full system. (a)--(c)~Zero field: frustrated triangles first appear as bound pairs, defect triangles only later. (d),(e)~$D=1$ below and above $\Tc=0.528$: the $\sqrt3\times\sqrt3$ order survives $13\%$ frustrated triangles. (f)~Infinite temperature, where the defect fraction is the exact Ising value $2/8$. The densities agree with long runs at $L=24$ [e.g., at $T=0.45$, frustrated $0.109$ versus $0.119$ and defect $0.0035$ versus $0.0038$; at $T=\infty$ the run average $0.3996(1)$ versus the exact $0.399$]; single snapshots of this size fluctuate by about $\pm0.01$.}
\label{fig:snap}
\end{figure*}

Figure~\ref{fig:snap} shows how the configurations evolve with temperature. At $T=0.30$ [Fig.~\ref{fig:snap}(a)] frustrated triangles ($3.4\%$) appear almost exclusively as adjacent pairs, each sharing a single exposed equal-spin bond, and defect triangles are practically absent. Frustrated triangles become more numerous and join into short strings at $T=0.45$ [Fig.~\ref{fig:snap}(b)], where the first defect triangles appear; at $T=0.70$ both are abundant [Fig.~\ref{fig:snap}(c)].

\begin{figure*}[t]
\includegraphics[width=\textwidth]{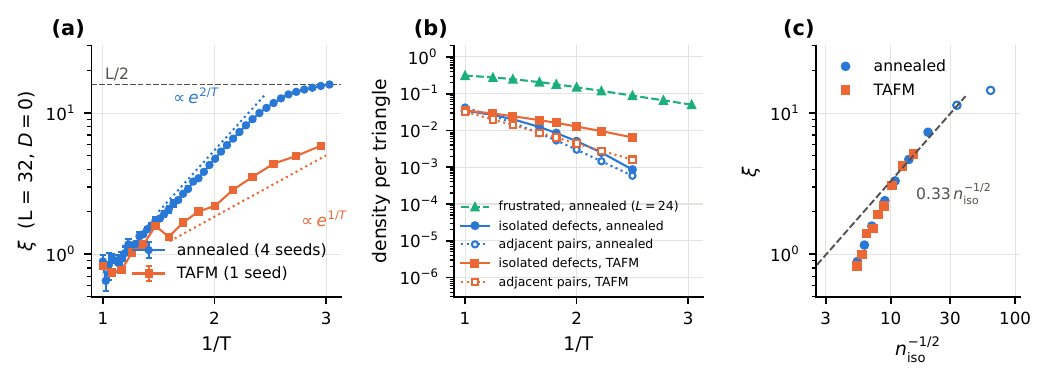}
\caption{Annealing doubles the activation energy of the zero-field correlation length, yet $\xi$ remains the same function of the density of isolated defects in both models. (a)~Correlation length versus $1/T$ at $L=32$; dotted lines are guides with slopes $2$ and $1$. The annealed model (four seeds) grows as $e^{2/T}$ until it saturates at $L/2$; the fixed-bond TAFM (one seed) grows as $e^{1/T}$. (b)~Densities per triangle of isolated defects (sharing no bond with another defect; solid) and of defects in adjacent pairs (dotted), at $L=32$ averaged over four seeds, and of frustrated triangles ($L=24$). Frustrated triangles remain one to two orders of magnitude more abundant than defects. (c)~Correlation length versus $n_{\rm iso}^{-1/2}$, the mean distance between isolated defects, with $\xi$ from (a) interpolated to the temperatures of (b); only temperatures inside the range of both data sets are shown. The two models, which reach a given $n_{\rm iso}$ at temperatures differing by $25$--$35\%$, fall on one curve; open symbols are annealed points where $\xi$ approaches $L/2$. The dashed line is $0.33\,n_{\rm iso}^{-1/2}$.}
\label{fig:xi}
\end{figure*}

The key quantitative result is the correlation length [Fig.~\ref{fig:xi}(a)]. Plotted against $1/T$, $\ln\xi$ has slope $1.98$--$1.99$ in the annealed model, until $\xi$ saturates at $L/2$, whereas the fixed-bond TAFM on the same lattice gives a slope of about $1.0$--$1.3$. The correlation length therefore grows exponentially faster when bonds are annealed. This happens although frustrated triangles are far from rare [Fig.~\ref{fig:xi}(b)]. Their density falls only as $e^{-1/T}$, reaching $0.126$ at $T=0.46$ and still $0.055$ at $T=0.34$, one to two orders of magnitude above the density of defect triangles.

\section{Mechanism: defect-cost doubling and confinement}
\label{sec:mech}

The two observations have a simple energetic explanation (Fig.~\ref{fig:mech}).

\paragraph*{Isolated defects cost twice as much.} In the fixed-bond TAFM every triangle pays for one unsatisfied bond, and each defect triangle costs one extra unit wherever it is: flipping a spin that has two equal-spin neighbors in a ground state creates two defect triangles at extra cost $2$. In the annealed ground state the unsatisfied bond of every triangle is switched off and costs nothing. A defect triangle has three equal-spin bonds, but a pairing can switch off only one of them, so at least two stay exposed. For defects that share no bond the exposed bonds are distinct, and each such isolated defect costs at least $2$, twice the TAFM value. Two defects that share a bond, however, also share an exposed bond, and the bound no longer applies. Table~\ref{tab:mech} lists the exact minimum $\min_M H(\sigma,M)$ of Eq.~(\ref{eq:Feff}) for every defect configuration created by a single spin flip, obtained by maximum-weight matching on periodic lattices with $L=6$ and $9$. Two defects that share no bond cost $4$. Two defects that share a bond cost $\min(4,\,3+2\mu)$: each can pair with an outer neighbor so that only three equal-spin bonds remain exposed, at the price of displacing the matching and leaving two frustrated triangles. For $\mu\ge1/2$ this is no longer favorable, and the pair costs $4$. Larger clusters are cheaper per defect: four defects around a flipped spin cost $5$, and six cost $6$, as in the TAFM. Annealing therefore doubles the cost of a defect only when it stands alone. The isolated defects carry vortex charge, whereas adjacent pairs and compact clusters are neutral (see below and Fig.~\ref{fig:mech}(h)). These energies are properties of $\min_M H(\sigma,M)$ and do not depend on treating the matching as a thermal variable; they hold equally in a model where the matching always relaxes to the optimum for the given spins.

\paragraph*{Numerical check.} We measured the densities of isolated defects, $n_{\rm iso}$, and of defects in adjacent pairs separately [$L=32$, four seeds; Fig.~\ref{fig:xi}(b) and Table~\ref{tab:mech}]. For $0.4\le T\le0.6$ the adjacent pairs follow their exact costs, with activation energies $2.03$ (TAFM) and $3.20$ (annealed, exact value $3$). The isolated defects have lower effective activation energies in both models, $1.30$ and $3.20$, because their density also contains the entropy of logarithmically interacting vortices~\cite{Yin2000}; their ratio, $2.5$, reflects the doubled cost. The total defect density mixes the two classes, and its slope ($1.49$ and $3.20$) has no simple interpretation. The correlation lengths, which are set by the free vortices, grow with slopes $1.0$--$1.3$ and $1.98$--$1.99$, in the ratio of two.

\begin{table*}[t]
\caption{Defect energetics: fixed-bond TAFM versus annealed bonds (zero field; $\mu=0$ unless stated). Energies in units of the bond cost.}
\label{tab:mech}
\begin{ruledtabular}
\begin{tabular}{lccc}
Quantity & TAFM & Annealed & Ratio \\
\hline
\multicolumn{4}{l}{Exact minimum energy after one spin flip (Fig.~\ref{fig:mech})} \\
\quad two defects, no shared bond & 2 & 4 & 2 \\
\quad two defects sharing a bond & 2 & $\min(4,3+2\mu)$ & 1.5--2 \\
\quad four defects & 4 & 5 & 1.25 \\
\quad six defects & 6 & 6 & 1 \\
\multicolumn{4}{l}{Activation energies, $0.4\le T\le0.6$} \\
\quad adjacent-pair defects ($L=32$) & 2.03 & 3.20 & 1.58 \\
\quad isolated defects, $n_{\rm iso}$ ($L=32$) & 1.30 & 3.20 & 2.46 \\
\quad all defects ($L=32$) & 1.49 & 3.20 & 2.15 \\
\quad $\xi$ ($L=32$) & 1.0--1.3 & 1.98--1.99 & $\approx2$ \\
\end{tabular}
\end{ruledtabular}
\end{table*}

\paragraph*{Frustrated triangles are confined.} Releasing a dimer creates two adjacent frustrated triangles and exposes the bond they share, at cost $1+2\mu$; at $\mu=0$ the measured activation energy of their density is $1.0$. Separating the pair by a distance $r$ leaves a string of unsatisfied bonds between them, whose energy grows linearly with $r$. Frustrated triangles are therefore bound in pairs, as the snapshots show [Fig.~\ref{fig:snap}(a)], and a bound pair does not change the height field at large distances. The zero-field correlations are controlled by the rare but costly isolated defects, not by the abundant but confined frustrated triangles. The field response of Sec.~\ref{sec:chi} confirms this with a local observable: although the annealed model has an order of magnitude more excitations than the TAFM at the same temperature, its magnetization deviates much less from the ground-state value.

\paragraph*{Height-field picture.} The two kinds of excitation differ topologically. A defect triangle is a vortex of the height field of the spins~\cite{BloteHilhorst1982,Nienhuis1984,Yin2000}; annealing leaves the $T=0$ manifold, and hence its stiffness, unchanged, and only squares the fugacity of a free vortex, from $e^{-1/T}$ to $e^{-2/T}$. Two defects that share a bond are a vortex and an antivortex at the shortest distance; they are neutral and do not enter the screening of the height field. A frustrated triangle, by contrast, carries no charge of the spin height field at all: as long as it is not also a defect, its spins still have exactly one equal-spin bond, so the spin configuration remains a TAFM ground state. It is a vortex of the height field of the \emph{matching}, and the string that binds a pair is the region where the matching deviates from the dimer covering $D(\sigma)$ formed by the equal-spin bonds of $\sigma$.

\paragraph*{Renormalization-group view.} This picture makes the comparison with the TAFM a statement about the bare parameters of a single Coulomb-gas flow. At $T=0$ the spin height field has the TAFM stiffness, fixed by $\eta=1/2$, in both models, and a defect triangle is a vortex of scaling dimension $x_v=1/(2\eta)=1$. With $x_v<2$ the vortex fugacity $y$ is relevant and generates the correlation length $\xi\propto y^{-1/(2-x_v)}=y^{-1}$, at which the density of free vortices is $\propto\xi^{-2}$. For the TAFM, $y\propto e^{-1/T}$ gives $\xi\propto e^{1/T}$, the leading behavior of the exact result $\xi^{-1}=-\ln\tanh(1/2T)$~\cite{Stephenson1970,Jacobsen1997}. Annealing changes only the bare fugacity of a free vortex, to $y\propto e^{-2/T}$, and the same flow gives $\xi\propto e^{2/T}$; the exponent therefore follows without adjustable parameters. The amplitude does not, because it contains the entropy of the defect excitations, which differs between the models: for $0.4\le T\le0.6$ the measured $n_{\rm iso}e^{2/T}$ is $0.5$--$1.0$ in the TAFM, while $n_{\rm iso}e^{4/T}$ is $10$--$19$ in the annealed model, reflecting the many matchings that accompany an isolated defect. As a result $\xi_{\rm ann}(T)\approx0.10\,e^{1.94/T}$ is three to four times smaller than the extrapolated $\xi_{\rm TAFM}(T/2)\approx0.29\,e^{2.08/T}$ rather than equal to it. The parameter-free prediction is instead that $\xi$ is a function of the density of free vortices alone, $\xi\simeq c\,n_{\rm iso}^{-1/2}$, with the same $c$ in both models because the stiffness is the same. Figure~\ref{fig:xi}(c) shows this: at equal $n_{\rm iso}$ the ratio $\xi_{\rm ann}/\xi_{\rm TAFM}$ is $0.98$--$1.07$ for $T_{\rm ann}\ge0.5$, although the temperatures differ by $25$--$35\%$ and the annealed model contains $10$--$20$ times more frustrated triangles than defect triangles. Frustrated triangles therefore do not renormalize the spin stiffness measurably at this level. Using the total defect density instead gives a systematic excess of $8$--$21\%$, because neutral adjacent pairs, which do not screen, make up a larger fraction of the defects in the annealed model ($37\%$ at $T=0.5$, against about $18\%$ in the TAFM at the same $n_{\rm iso}$).

\begin{figure*}[t]
\includegraphics[width=\textwidth]{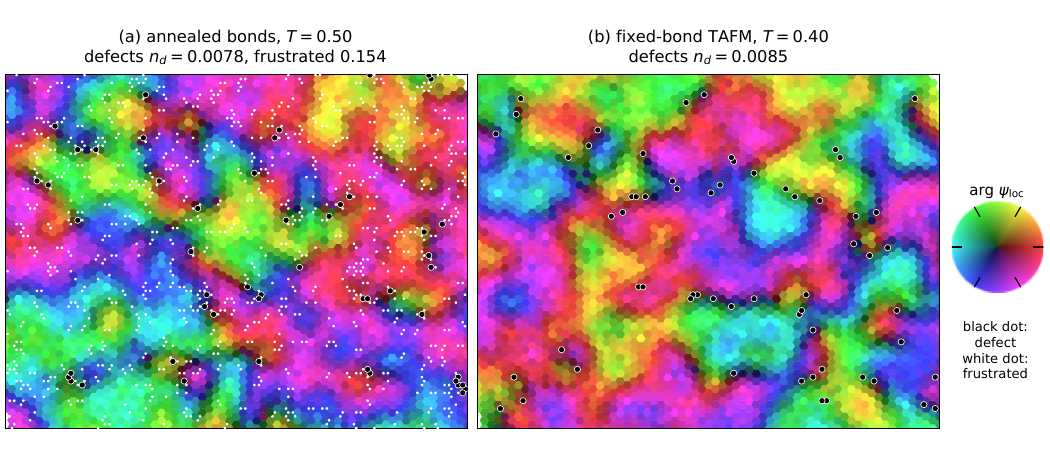}
\caption{At equal defect density the two models have the same phase texture: vortices sit on defect triangles, and frustrated triangles are scattered without effect. Phase of the local $\sqrt3\times\sqrt3$ order parameter ($D=0$, $L=48$, windows of $34\times26$ lattice units; single equilibrium configurations, heated from exact ground states for $2\times10^4$ sweeps). Hue: ${\rm arg}\,\psi_{\rm loc}$ (color wheel, ticks at the six manifold states); brightness: $|\psi_{\rm loc}|$. Black dots: defect triangles; white dots: frustrated triangles. (a)~Annealed bonds, $T=0.50$. (b)~Fixed-bond TAFM, $T=0.40$.}
\label{fig:vortex}
\end{figure*}

Figure~\ref{fig:vortex} shows this directly, using the correspondence of Fig.~\ref{fig:mech}(e)--(h). We color each site by the phase of the local order parameter $\psi_{\rm loc}=\sum_j(2\sigma_j-1)e^{2\pi i s_j/3}$, summed over the $19$ sites within two steps, where $s_j$ is the sublattice index; the six $\sqrt3\times\sqrt3$ states of the manifold appear as six colors. At equal defect density the annealed model at $T=0.50$ and the TAFM at $T=0.40$ look alike: domains of similar size, separated by dark walls where $|\psi_{\rm loc}|$ is small, with the defects on the walls. Computing the winding of the phase around every elementary triangle confirms that the vortices of $\psi_{\rm loc}$ are the defects: $97\%$ (annealed) and $100\%$ (TAFM) of the vortex cores lie within $1.5$ lattice spacings of a defect triangle. The number of vortices matches the number of isolated defects rather than of all defects: $68$ vortices against $64$ isolated and $108$ total defects in the annealed snapshot, and $91$ against $96$ and $118$ in the TAFM. Defects that share a bond are neutral pairs and do not wind the phase. The $15\%$ frustrated triangles of the annealed model, by contrast, are scattered through the domains without disturbing the phase: $6\%$ of them lie within $1.5$ spacings of a vortex, the same fraction as for randomly placed triangles ($6.3\%$).

Frustrated triangles can therefore influence the spins only through the $\sigma$ dependence of $Z_{\rm MD}(\sigma)$ in Eq.~(\ref{eq:Feff}), and this dependence is absent at the lowest orders. For any ground state $\sigma$ there are $\Ntri/2$ dimers, each of which can be released at cost $1+2\mu$; every further step of a string costs $1$ and can proceed in two directions. These terms are the same for all ground states. The first $\sigma$-dependent term is a closed alternating loop around a single hexagon, which costs $3$ and exists only around a spin that can be flipped at zero energy. To leading order it would contribute $Z_{\rm MD}(\sigma)\propto1+N_{\rm flip}(\sigma)\,e^{-3/T}$, i.e.\ an effective reward of order $T e^{-3/T}$ per flippable spin. Such a term favors the flippable, $\sqrt3\times\sqrt3$-like configurations of the manifold, an order-by-disorder effect of the matching fluctuations that is absent in the fixed-bond TAFM. We conjecture that this term is present but have not measured it. It would be consistent with the rise of $\Tc$ with $\mu$: these loops do not involve frustrated triangles and become the dominant matching excitation when frustrated triangles are suppressed.

\section{Crystallization in a field}
\label{sec:field}

\subsection{Validation on the fixed-bond TAFM}

Before comparing the two models we checked that our code and analysis reproduce the known TAFM critical line (Table~\ref{tab:valid}). At $h/J=3$ we obtain $\Tc/J=1.3436(20)$, against $1.3440$ from $C_3$-symmetric CTMRG~\cite{Nyckees2023}, with exponents $1/\nu=1.18(10)$, $\gamma/\nu=1.757(46)$, and $2\beta/\nu=0.242(76)$, all consistent with the three-state Potts values $1.2$, $1.733$, and $0.267$. At $h/J=1$ we obtain $\Tc/J=0.9426(20)$, within $0.3\%$ of the literature value $0.9458$~\cite{Qian2004}. Two finite-size features of this lattice and order parameter---a $\gamma/\nu$ slightly above the Potts value and a negative Binder minimum at large $L$---appear identically in both models and are therefore not attributed to annealing.

\begin{table}[t]
\caption{Validation on the fixed-bond TAFM.}
\label{tab:valid}
\begin{ruledtabular}
\begin{tabular}{lccc}
$h/J$ & $L$ & $\Tc/J$ (this work) & Literature \\
\hline
1 & 24--96 & 0.9426(20) & 0.9458~\cite{Qian2004} \\
3 & 24--64 & 1.3436(20) & 1.3440~\cite{Nyckees2023} \\
\end{tabular}
\end{ruledtabular}
\end{table}

\subsection{\texorpdfstring{Three-state Potts transition with a higher $T_c$}{Three-state Potts transition with a higher Tc}}

\begin{figure*}[t]
\includegraphics[width=\textwidth]{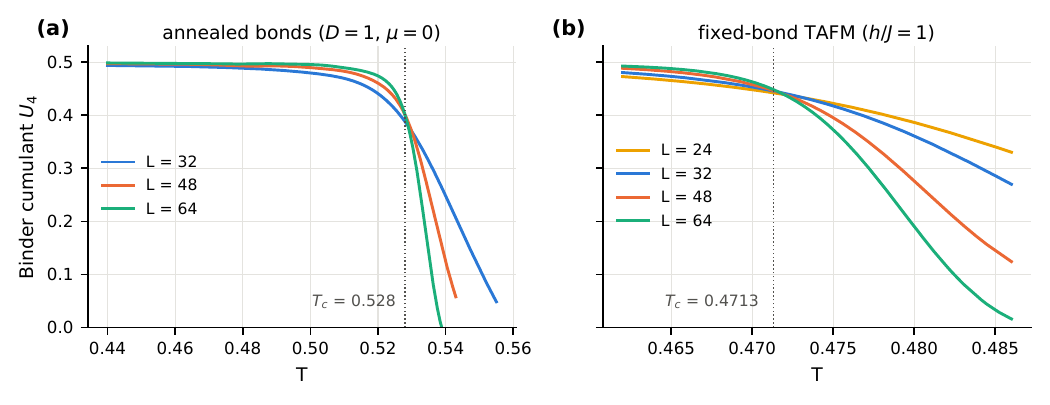}
\caption{Annealed bonds raise the field-induced Potts transition at $h/J=1$ from $\Tc=0.4713$ to $0.528$. Binder cumulant of the hub order parameter. (a)~Annealed bonds, $D=1$, $\mu=0$: curves for $L=32$, $48$, $64$ cross at $\Tc=0.528$. (b)~Fixed-bond TAFM at $h/J=1$, analyzed identically: $\Tc=0.4713$. Colors denote system size consistently in all figures.}
\label{fig:binder}
\end{figure*}

At $D=1$ ($h/J=1$) and $\mu=0$ the Binder cumulants of $L=32$, $48$, and $64$ cross at $\Tc=0.528(2)$ [Fig.~\ref{fig:binder}(a)], compared with $0.4713(10)$ for the fixed-bond TAFM analyzed identically [Fig.~\ref{fig:binder}(b)]. Extending to $L=96$ (direct runs of $1.1\times10^6$ sweeps) places the $L=64/96$ crossing between $T=0.526$ and $0.528$, confirming this value. The transition is continuous. The energy distribution at the heat-capacity peak is unimodal: the depth $\ln(P_{\max}/P_{\min})$ between noise-level local maxima decreases as $0.037$, $0.011$, and $0.008$ for $L=32$, $48$, and $64$, whereas a first-order transition would make it grow. Two peaks in the distribution of $|\psi|$ are a geometric effect of $0\le m_k\le1$, which confines $\psi$ to a triangle in the complex plane, not phase coexistence.

The exponents of the two models agree within errors and with the three-state Potts values (Table~\ref{tab:exp}). At $\Tc$ the effective $\eta$ from $\psi^2\propto L^{-\eta}$ ($L=32$--$96$) rises steeply, from $0.11(3)$ at $T=0.522$ to $0.34(5)$ at $T=0.528$; interpolated to $\Tc\approx0.527$ it gives $\eta\approx0.27$, consistent with the Potts value $4/15$~\cite{Wu1982}. Because the uncertainty of $\Tc$ ($\pm0.002$) translates into $\pm0.1$ in $\eta$, this value alone cannot exclude $\eta=4/9$. A sharper criterion is the width of the critical window: at $\mu=0$ the effective $\eta$ changes from $0.1$ to $0.34$ within $\Delta T/\Tc\approx0.01$, and at $T/\Tc\approx0.9$ the cumulant already reaches $U_4\to0.5$ [Fig.~\ref{fig:window}(a)]. This is ordinary Potts finite-size behavior.

\begin{table}[b]
\caption{Critical exponents at $h/J=1$. $L=24$--$96$ for the TAFM and $L=32$--$64$ for the annealed model.}
\label{tab:exp}
\begin{ruledtabular}
\begin{tabular}{lccc}
Quantity & TAFM & Annealed, $\mu=0$ & 3-state Potts \\
\hline
$\Tc$ (model units) & 0.4713(10) & 0.5280(20) & --- \\
$1/\nu$ & 1.12(15) & 1.23(40) & 1.2 \\
$\gamma/\nu$ (at $\Tc$) & 1.81(4) & 1.67(16) & 1.733 \\
$\gamma/\nu$ ($\max\chi'$) & 1.85(4) & 1.79(14) & 1.733 \\
$2\beta/\nu$ & 0.19(4) & 0.33(16) & 0.267 \\
$d\ln C_{\max}/d\ln L$ & 0.33(2) & 0.23(5) & $\alpha/\nu=0.4$ \\
\end{tabular}
\end{ruledtabular}
\end{table}

Universality is thus preserved: although the bonds are annealed and the number of frustrated triangles fluctuates strongly, the broken symmetry is the same $Z_3$ as in the TAFM, and so is the critical behavior. The heat-capacity exponent $\alpha/\nu$ is not determined in either model because of a large regular background. The same procedure gives $0.33(2)$ for the fixed-bond TAFM against the Potts value $0.4$, so this is a common limitation of the lattice sizes used, not a property of the annealed bonds. The number of frustrated triangles is not constrained. At fixed $\mu$ the relevant heat capacity is $C_\mu$, and the Fisher renormalization of exponents expected for a constrained annealed variable~\cite{Fisher1968} does not apply; it would apply to the ensemble at fixed $n_{\rm mon}$, whose heat capacity is $C_n$ of Sec.~\ref{sec:mu}. The rise of $\Tc$ is measured directly here for $h/J=D=1$. At smaller fields Monte Carlo cannot separate the annealed transition from a zero-field finite-size crossover. The Coulomb-gas prediction of Sec.~\ref{sec:rgline} reproduces the $D=1$ value and extends the line to $D\to0$.

\section{Tuning frustrated triangles}
\label{sec:mu}

\subsection{Transition temperature}

\begin{figure}[t]
\includegraphics[width=\columnwidth]{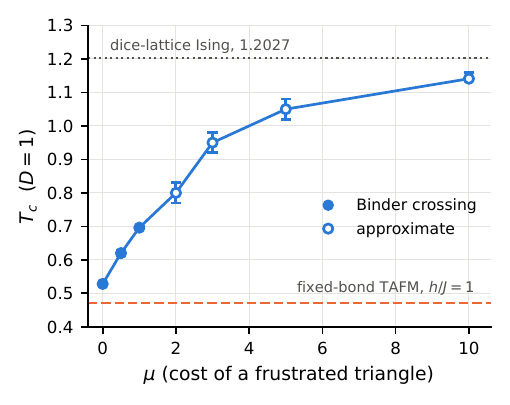}
\caption{Suppressing frustrated triangles raises $\Tc$ monotonically ($D=1$). Filled symbols: Binder crossings; open symbols: approximate values from the spin order parameter. The bar at $\mu=10$ is asymmetric: its lower part is the error of the $L=24$--$48$ crossing, its upper part extends to $T=1.16$, where $U_4$ drops for all $L\le96$. Dashed line: fixed-bond TAFM at $h/J=1$. Dotted line: Ising model on a fixed dice lattice, shown for scale; the $\mu\to\infty$ limit need not approach it.}
\label{fig:tcmu}
\end{figure}

Raising the cost $\mu$ of frustrated triangles raises $\Tc$ monotonically, from $0.528$ at $\mu=0$ to $1.141$ at $\mu=10$ (Table~\ref{tab:mu}, Fig.~\ref{fig:tcmu}), so frustrated triangles are the main factor that lowers the ordering temperature. At $\mu=5$ ordered and random starts converge to the same state, so the large-$\mu$ values are not kinetically trapped. At $\mu=10$ the frustrated-triangle density is at most $1.4\times10^{-4}$ per triangle, yet $\Tc$ remains about $5\%$ below the fixed dice-lattice value $1.2027$. There is no reason for the two to coincide: even without frustrated triangles, hexagon flips let the tiling fluctuate, so the $\mu\to\infty$ limit is an Ising model on a fluctuating lozenge tiling rather than on a fixed dice lattice.

\begin{table}[b]
\caption{Transition temperature versus $\mu$ at $D=1$.}
\label{tab:mu}
\begin{ruledtabular}
\begin{tabular}{lll}
$\mu$ & $\Tc$ & Method \\
\hline
0 & 0.528(2) & spin and hub Binder crossing, $L\le96$ \\
0.5 & 0.620(7) & hub Binder crossing, $L\le48$ \\
1 & 0.696(4) & hub Binder crossing, $L\le48$ \\
2 & $\approx0.80(3)$ & spin order parameter \\
3 & $\approx0.95(3)$ & spin order parameter \\
5 & 1.03--1.07 & spin order parameter \\
10 & 1.141(3) & spin Binder crossing, $L=24$--$48$ \\
\end{tabular}
\end{ruledtabular}
\end{table}

For $\mu\le2$ the low-temperature phase has ordinary long-range order: for $\mu=0$, $1$, $1.25$, $1.5$, $1.75$, and $2$ the effective $\eta$ of $\psi_s^2$ vanishes at $T/\Tc\approx0.85$--$0.95$ and $U_4\to0.5$ with increasing $L$ (e.g., $U_4=0.499$--$0.500$ at $\mu=0$, $T=0.44$). At $\mu=0.5$ the spin order parameter gives $\gamma/\nu=1.69(24)$ and $2\beta/\nu=0.31(24)$ ($L=24$--$48$, eight seeds), consistent with Potts values but not precise enough to fix the universality class.

\subsection{Heat capacity: half comes from counting frustrated triangles}

\begin{figure}[t]
\includegraphics[width=\columnwidth]{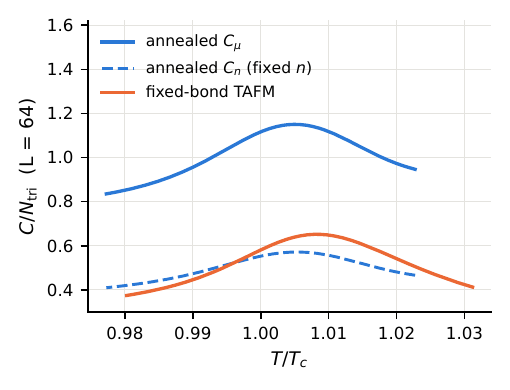}
\caption{Fluctuations in the number of frustrated triangles carry about half of the annealed heat capacity at $\Tc$ ($\mu=0$, $L=64$). The annealed $C_\mu$ is about $1.7$ times the fixed-bond TAFM value; at fixed number of frustrated triangles ($C_n$) it is comparable to the TAFM.}
\label{fig:heat}
\end{figure}

The heat capacity at fixed $n_{\rm mon}$ follows from the grand-canonical one as
\begin{equation}
C_n=C_\mu-\beta^2\,\frac{{\rm cov}(E,n)^2}{{\rm var}(n)} .
\label{eq:Cn}
\end{equation}
At $\mu=0$ about half of $C_\mu(\Tc)$, and at $\mu>0$ about two thirds, comes from fluctuations of the number of frustrated triangles (Table~\ref{tab:heat}). At $L=64$ the annealed $C_\mu$ is about $1.7$ times the fixed-bond TAFM value, while $C_n$ is of the same size as the TAFM heat capacity (Fig.~\ref{fig:heat}). For $\mu>0$ the frustrated-triangle contribution forms a broad hump shifted above $\Tc$; with three sizes this background cannot be separated from a singular part.

\begin{table*}[t]
\caption{Heat capacity per triangle at $\Tc$ and its decomposition, Eq.~(\ref{eq:Cn}).}
\label{tab:heat}
\begin{ruledtabular}
\begin{tabular}{lcccc}
$\mu$ & $L$ & $C_\mu$ & $C_n$ & ${\rm corr}(E,n)$ \\
\hline
0 & 32 / 48 / 64 & 0.97 / 1.03 / 1.12 & 0.48 / 0.51 / 0.55 & 0.71 \\
0.5 & 24 / 32 / 48 & 0.94 / 0.98 / 1.01 & 0.31 / 0.33 / 0.34 & 0.82 \\
1 & 24 / 32 / 48 & 0.77 / 0.80 / 0.87 & 0.25 / 0.26 / 0.27 & 0.82--0.83 \\
\end{tabular}
\end{ruledtabular}
\end{table*}

\section{Low-temperature field response and the small-field transition line}
\label{sec:chi}

\begin{figure*}[t]
\includegraphics[width=\textwidth]{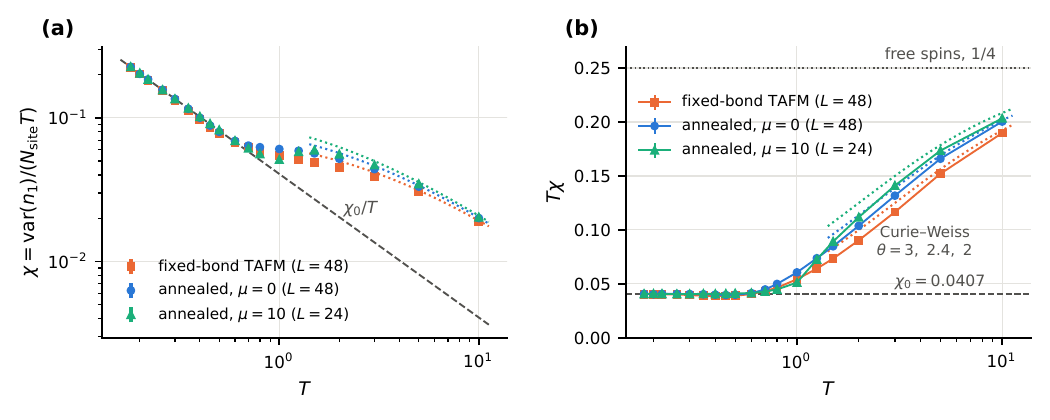}
\caption{Both models share the low-temperature susceptibility $\chi_0/T$ of the ground-state manifold and differ at high temperature only through the fraction of active bonds (zero field). (a)~$\chi$ versus $T$; dashed line: $\chi_0/T$ with $\chi_0=0.0407$ from the ground-state manifold; dotted lines: Curie--Weiss forms $\tfrac14/(T+\theta)$ with $\theta=3$ (TAFM, all bonds active), $2.4$ (annealed, $20\%$ of bonds switched off at $\beta=0$) and $2$ (complete matching). (b)~$T\chi$: both models reach the same $\chi_0$ at low $T$.}
\label{fig:chi}
\end{figure*}

The field $D$ couples to the number $n_1$ of sites in state $1$, so the uniform susceptibility is
\begin{equation}
\chi=-\frac{1}{N_{\rm site}}\frac{\partial\langle n_1\rangle}{\partial D}=\frac{{\rm var}(n_1)}{N_{\rm site}\,T}.
\label{eq:chi}
\end{equation}
Figure~\ref{fig:chi} shows $\chi$ in zero field for both models ($L=24$ and $48$ agree at all temperatures; four seeds each). Its temperature dependence has three regimes, each fixed by a simple property of the model.

\paragraph*{High temperature: the fraction of active bonds.} For $T\gg1$ the spins are nearly free, $T\chi\to1/4$, and the first correction gives the Curie--Weiss form $\chi\simeq\tfrac14/(T+\theta)$ with $\theta=6J f_{\rm act}$, where $f_{\rm act}$ is the fraction of active bonds. For the TAFM $f_{\rm act}=1$ and $\theta=3$. In the annealed model at $\beta=0$ dimers cover $(1-0.399)\Ntri/2$ of the $9L^2$ bonds, i.e.\ $20\%$, so $\theta\approx2.4$; a complete matching would switch off one third of the bonds and give $\theta=2$. The fits give $\theta=3.00(5)$ for the TAFM and $2.35$--$2.47$ for the annealed model, and at $\mu=10$, where frustrated triangles are suppressed and more bonds are switched off, $\theta_{\rm eff}\approx2.3$ already at $T=3$--$10$. Consequently the annealed susceptibility is $11$--$15\%$ larger at $T=1$--$2$.

\paragraph*{Low temperature: the ground-state manifold.} Unlike an unfrustrated antiferromagnet, whose susceptibility vanishes exponentially, both models obey $\chi\simeq\chi_0/T$ for $T\lesssim0.3$, with the same constant. As $T\to0$ the system is confined to the TAFM ground-state manifold, shared exactly by the two models (Sec.~\ref{sec:exact}), and $D$ enters its Boltzmann weight only through the reduced field
\begin{equation}
H=\frac{D}{2T}=\frac{h}{T}.
\label{eq:H_reduced}
\end{equation}
The magnetization is a smooth function of $H$ in the manifold, so $T\chi\to\chi_0={\rm var}(n_1)/N_{\rm site}$ evaluated in the manifold. Sampling the manifold directly with zero-energy spin flips gives $\chi_0=0.04065(9)$, $0.04073(8)$ and $0.04069(8)$ for $L=24$, $48$ and $96$, with no $\ln L$ growth. A finite $\chi_0$ is consistent with the height picture, in which the uniform magnetization is the marginal gradient operator of the height field~\cite{BloteNightingale1993}. Between these regimes the TAFM alone shows a shallow dip, $T\chi=0.0385$--$0.039$ at $T=0.35$--$0.5$, where its defect density rises from $2\times10^{-3}$ to $2\times10^{-2}$; the annealed model, with many more frustrated triangles but few defects, does not.

\begin{figure*}[t]
\includegraphics[width=\textwidth]{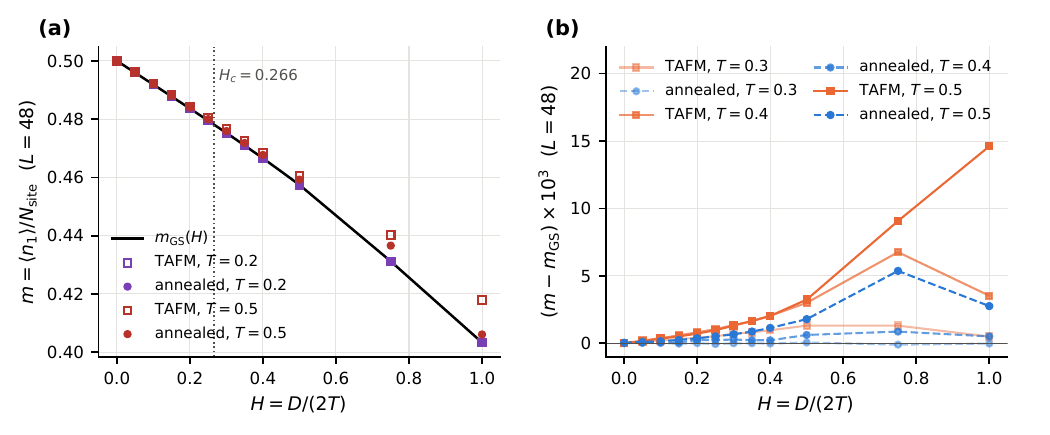}
\caption{At low temperature the magnetization depends on field and temperature only through $H=D/(2T)$, and the annealed model follows the ground-state curve more closely ($L=48$). (a)~Magnetization versus $H=D/(2T)$. Solid line: $m_{\rm GS}(H)$ of the ground-state manifold; open squares: fixed-bond TAFM; filled circles: annealed model. At $T=0.2$ both collapse on $m_{\rm GS}$. (b)~Deviation from $m_{\rm GS}(H)$ at $T=0.3$, $0.4$, $0.5$ (light to dark). The annealed model stays closer to the ground-state response, although it has $9$--$18$ times more excitations.}
\label{fig:mH}
\end{figure*}

\paragraph*{Reduced-field scaling.} Equation~(\ref{eq:H_reduced}) predicts that at low temperature the magnetization $m=\langle n_1\rangle/N_{\rm site}$ depends on $D$ and $T$ only through $H$, and equals the ground-state-manifold curve $m_{\rm GS}(H)$. We computed $m_{\rm GS}(H)$ by zero-energy dynamics weighted by $e^{-2H n_1}$ and compared it with both models at $T=0.2$--$0.5$, choosing $D=2HT$ (Fig.~\ref{fig:mH}). At $T=0.2$ both models fall on $m_{\rm GS}(H)$ within $4\times10^{-5}$ over $0\le H\le1$. The curve itself is smooth through the Kosterlitz--Thouless locking field $H_c\approx0.266$~\cite{BloteNightingale1993,Qian2004}, as expected for an essential singularity.

At higher temperatures the two models leave the curve at different rates (Table~\ref{tab:mH}). The annealed model stays much closer although it has $9$--$18$ times more excitations, because what moves $m$ away from the ground-state value is the defect triangles, not the bound frustrated-triangle pairs. This is independent, size-independent evidence for the confinement picture of Sec.~\ref{sec:mech}, and it points in the same direction as the higher $\Tc$ of the annealed model at $D=1$.

\begin{table}[b]
\caption{Deviation from the ground-state field response: rms of $m-m_{\rm GS}(H)$ over $0\le H\le1$ ($L=48$), and the ratio of excitation densities (frustrated triangles in the annealed model, defect triangles in the TAFM).}
\label{tab:mH}
\begin{ruledtabular}
\begin{tabular}{cccc}
$T$ & TAFM & Annealed & Excitations ann./TAFM \\
\hline
0.2 & $3\times10^{-5}$ & $4\times10^{-5}$ & 73 \\
0.3 & $7\times10^{-4}$ & $4\times10^{-5}$ & 18 \\
0.4 & $2.6\times10^{-3}$ & $4\times10^{-4}$ & 11 \\
0.5 & $5.1\times10^{-3}$ & $1.9\times10^{-3}$ & 9 \\
\end{tabular}
\end{ruledtabular}
\end{table}

\subsection{Transition line at small fields}
\label{sec:rgline}

At small $D$ the transition moves to low temperature, where Monte Carlo fails. For $D\le0.3$ the Binder crossings at $L\le64$ coincide with the temperature at which the zero-field correlation length reaches $L$, and resolving the transition would require $L$ of a few hundred for the TAFM and of order $10^4$ for the annealed model. This is, however, the regime in which the Coulomb-gas description of Sec.~\ref{sec:mech} is controlled, because excitations are dilute.

\begin{figure*}[t]
\includegraphics[width=\textwidth]{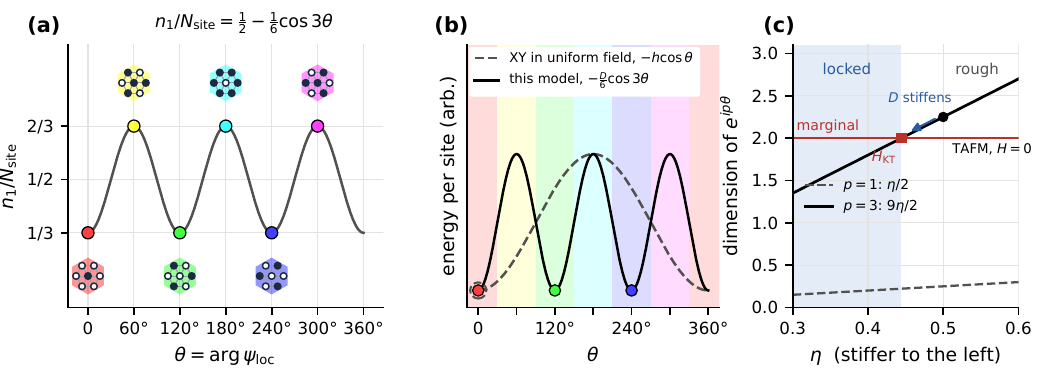}
\caption{The field acts on the phase as a threefold clock anisotropy, not as a uniform field. (a)~Fraction of sites in state $1$ for the six $\sqrt3\times\sqrt3$ states (patches: filled sites $\sigma=1$; colors as in Fig.~\ref{fig:mech}(e)); the three states with one sublattice in state $1$ have the lowest $n_1$. (b)~Energy of a uniform phase in a uniform XY field (dashed, one minimum) and in this model (solid, three minima). (c)~Scaling dimension of the anisotropy $e^{ip\theta}$ against the spin exponent $\eta$. The threefold term is irrelevant at the TAFM value $\eta=1/2$ (circle) and becomes marginal at $\eta=4/9$ (square), the Kosterlitz--Thouless locking point $H_{\rm KT}$ reached as the field stiffens the manifold; a uniform field ($p=1$) would always be relevant.}
\label{fig:clock}
\end{figure*}

\paragraph*{How the field acts on the phase.} In the phase language of Figs.~\ref{fig:mech}(e) and \ref{fig:vortex}, the six $\sqrt3\times\sqrt3$ states of the manifold are $\theta=k\pi/3$, $k=0,\dots,5$. One sublattice is in state $1$ for even $k$ and two for odd $k$, so that
\begin{equation}
\frac{n_1}{N_{\rm site}}=\frac12-\frac16\cos3\theta ,
\label{eq:n1theta}
\end{equation}
and within the manifold the field adds $-(D/6)\cos3\theta$ per site [Fig.~\ref{fig:clock}(a)]. The field therefore does not act like a uniform field on an XY spin, $-h\cos\theta$, which selects a single direction. It is a threefold clock anisotropy that selects three of the six states and leaves their permutation, a $Z_3$ symmetry, to be broken spontaneously [Fig.~\ref{fig:clock}(b)]. This is why the field-induced order melts through a three-state Potts transition rather than a smooth crossover; for $p\le4$ a clock anisotropy with vortices produces a direct transition without an intermediate phase~\cite{Jose1977}. The second difference concerns relevance [Fig.~\ref{fig:clock}(c)]. In the Gaussian theory of the manifold the operator $e^{ip\theta}$ has scaling dimension $x_p=p^2\eta/2$~\cite{Jose1977,Nienhuis1987}. A uniform field ($p=1$) would always be relevant, but for $p=3$ and the TAFM value $\eta=1/2$ the dimension is $9/4>2$: a weak $D$ cannot lock the phase, and the manifold stays rough. The field also stiffens the height field and lowers $\eta$~\cite{BloteNightingale1993,Qian2004}. Locking sets in when $\eta=4/9$ and $x_3=2$, which is the KT point $H_{\rm KT}$ of the $T=0$ manifold. The transition line below starts from this point, and the window of Sec.~\ref{sec:largemu} appears where $\Tc$ is high enough that the reduced field at the transition approaches $H_{\rm KT}$.

In that description the TAFM at low $T$ has two relevant parameters, the reduced field $H$ and the vortex fugacity $y$, and its critical line is a curve $y_c(H)$ in this plane. At $y=0$ the field locks the height field into the $\sqrt3\times\sqrt3$ state through a KT transition at $H_{\rm KT}$. For $H>H_{\rm KT}$ the locked phase survives a small vortex fugacity, and the renormalization-group (RG) flow near the Kosterlitz--Thouless (KT) point~\cite{KT1973,Jose1977} gives~\cite{Qian2004}
\begin{equation}
\ln\frac{1}{y_c(H)}\simeq{\rm const}+\frac{7\pi}{4\sqrt{2\alpha\,(H-H_{\rm KT})}} ,
\label{eq:yc}
\end{equation}
where $7/8=2-x_v$ is the eigenvalue of the vortex fugacity at the locking point and $\alpha$ is a nonuniversal constant. Equivalently $T_c\propto(H-H_{\rm KT})^{1/2}$ to leading order, the form used to fit the CTMRG line~\cite{Nyckees2023}. The flow, and hence the curve $y_c(H)$, depends only on the stiffness of the manifold and on the field, both of which are identical in the two models. The annealed model differs only in its bare $y$.

The critical line of the annealed model therefore follows from that of the TAFM by a correspondence of states: the annealed model at $(T,H)$ is critical where the TAFM at $(T',H)$ is, with $T'$ chosen so that the two vortex fugacities agree. Section~\ref{sec:mech} showed that $y\propto n_{\rm iso}^{1/2}$ with the same constant in both models [Fig.~\ref{fig:xi}(c)], so $T'(T)$ is fixed by $n_{\rm iso}^{\rm TAFM}(T')=n_{\rm iso}^{\rm ann}(T)$. We evaluate it from the zero-field densities of Fig.~\ref{fig:xi}(b), fitted as $\ln n_{\rm iso}+2E_v/T=c_0+c_1T+c_2T^2$, where $E_v=1$ and $2$ are the costs of an isolated defect and $n_{\rm iso}\propto y^2$ at low temperature. At low temperature $T'\to T/2$; at $T=0.3$, $0.4$, and $0.5$ we find $T'/T=0.62$, $0.67$, and $0.75$. For the TAFM line we use the form $T'=c_1\sqrt{H-H_{\rm KT}}+c_2(H-H_{\rm KT})$, fitted to the CTMRG point $(H,T)=(0.41,0.125)$~\cite{Nyckees2023}, our $D=0.5$ point $(0.747,0.335)$, and the $h/J=1$ point $(1.057,0.473)$~\cite{Qian2004}, with $H_{\rm KT}=0.266$~\cite{BloteNightingale1993} or $0.305$~\cite{Nyckees2023}. No parameter is adjusted to the annealed model.

\begin{figure*}[t]
\includegraphics[width=\textwidth]{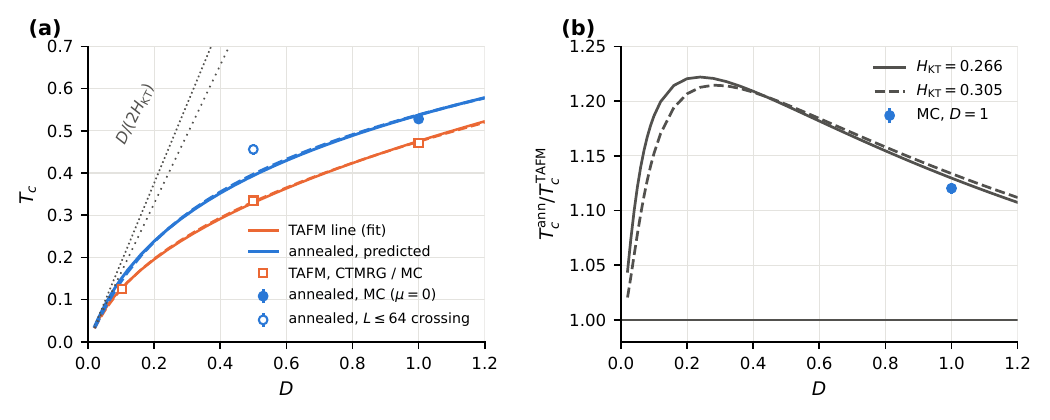}
\caption{Matching vortex fugacities maps the TAFM critical line onto an annealed line that lies higher at every field and joins it only as $D\to0$. (a)~Fixed-bond TAFM (orange, fit to the CTMRG and Monte Carlo points shown as open squares) and the annealed line predicted from it by matching vortex fugacities (blue), for $H_{\rm KT}=0.266$ (solid) and $0.305$ (dashed). Dotted lines: the common limit $D/(2H_{\rm KT})$. Filled circle: annealed Monte Carlo at $D=1$, not used in the prediction. Open circle: the $L\le64$ Binder crossing at $D=0.5$, which is not yet separated from the zero-field finite-size crossover. (b)~Ratio of the transition temperatures.}
\label{fig:rgline}
\end{figure*}

The result is shown in Fig.~\ref{fig:rgline}. At $D=1$ the predicted annealed transition is $\Tc=0.537$, against the measured $0.528(2)$; changing the matched fugacity by $\pm20\%$ moves the prediction by $\pm0.02$, which covers the measured value. That the agreement holds at $\mu=0$, where $15\%$ of the triangles are frustrated at $\Tc$, supports the assumption that frustrated triangles enter the spin physics only through the defect fugacity. At $D=0.5$ the prediction is $\Tc\approx0.39$, below the $L\le64$ crossing ($0.456$) and consistent with the finite-size origin of the latter.

The predicted line also addresses the small-field question. Because the annealed fugacity is always smaller at a given $T$, the annealed model orders at a lower reduced field, $H^{\rm ann}(T)=H^{\rm TAFM}(T')<H^{\rm TAFM}(T)$, and its $\Tc$ is predicted to be higher at every $D$. Both lines approach $D/(2H_{\rm KT})$ as $D\to0$, but the enhancement is not monotonic in $D$: it grows from $13\%$ at $D=1$ to about $22\%$ at $D\approx0.2$--$0.3$ and only then decreases, to about $10\%$ at $D=0.05$ and to zero in the limit (Fig.~\ref{fig:rgline}(b)). The maximum reflects two competing facts. At large $D$ the transition is at temperatures where the defect densities of the two models are similar ($T'/T\to1$); at small $D$ the line is pinned to $H_{\rm KT}$, where the fugacity no longer matters. In between, $T'\approx T/2$ and the shift of the critical field is $H^{\rm TAFM}(T)-H^{\rm TAFM}(T/2)$, which is of order $H-H_{\rm KT}$ itself. Both choices of $H_{\rm KT}$ give the same picture.

Two corrections are not included. The hexagon-loop term of Sec.~\ref{sec:mech} would stiffen the annealed height field and raise its line further. Frustrated triangles beyond their effect on $n_{\rm iso}$ are neglected, which Fig.~\ref{fig:xi}(c) supports at the level of a few percent. The prediction also implies the system sizes a direct test needs. At the predicted $\Tc$ the zero-field correlation length $0.10\,e^{1.94/T}$ is $\approx60$ at $D=0.3$ and $\approx350$ at $D=0.2$, so that $L$ of several hundred to a few thousand would be needed.

\section{\texorpdfstring{Large $\mu$}{Large mu}: an extended power-law window}
\label{sec:largemu}

\subsection{Observations}

\begin{figure*}[t]
\includegraphics[width=\textwidth]{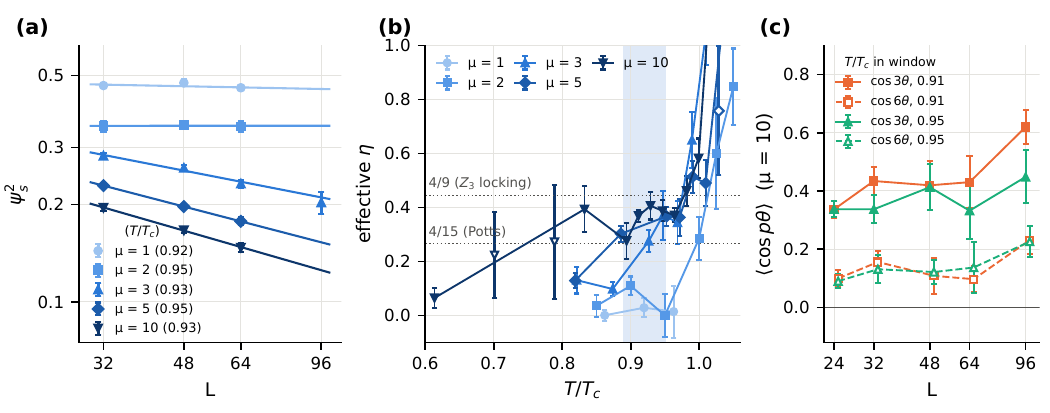}
\caption{For $\mu\ge3$ the spin order decays with system size over an extended range below $\Tc$ while remaining locked to the $Z_3$ directions. (a)~The raw finite-size data: $\psi_s^2$ versus $L$ at $T/\Tc\approx0.93$ (values in the legend), with weighted power-law fits. The data are flat for $\mu\le2$ and decay as a power law for $\mu\ge3$. (b)~Effective $\eta$ from such fits versus $T/\Tc$, obtained with one procedure for all points. For $\mu\le2$, $\eta\approx0$ up to $\Tc$; for $\mu\ge3$, $\eta$ rises to $0.1$--$0.4$ from $T/\Tc\approx0.85$. Open symbols: fits with $\chi^2/{\rm dof}>3$, deep in the ordered phase where the $\mu=10$ runs relax slowly. Dotted lines mark the Potts value $4/15$ and the $Z_3$-locking value $4/9$; shading, the window of Fig.~\ref{fig:window}. (c)~$\langle\cos3\theta\rangle$ (filled) and $\langle\cos6\theta\rangle$ (open) at $\mu=10$ inside the window, with jackknife errors: neither decreases from $L=24$ to $96$.}
\label{fig:eta}
\end{figure*}

For $\mu\ge3$ the spin order just below $\Tc$ decays with size, $\psi_s^2\propto L^{-\eta}$, over $L=32$--$96$ (Table~\ref{tab:eta}, Fig.~\ref{fig:eta}). The Binder cumulant in this window is about $0.46$ and nearly size independent; at the same $T/\Tc$ the effective $\eta$ of $\mu=3$ and $\mu=5$ agree within errors. The window widens with $\mu$, but even at $\mu=10$ long-range order returns at $T/\Tc\approx0.6$. Energy and $|\psi_s|$ distributions near $\Tc$ are unimodal, so the transition is not first order. The hub order parameter becomes small ($\psi^2\approx0.005$): the spins develop $\sqrt3\times\sqrt3$ correlations without the tiling crystallizing.

\begin{table}[b]
\caption{Effective $\eta$ from weighted fits $\psi_s^2\propto L^{-\eta}$ ($L=32$--$96$), recomputed from the raw time series with one procedure for all $\mu$. Runs at the same $(\mu,T,L)$, including the independent two-state runs of Appendix~\ref{app:impl}, are combined; errors are inflated by $\sqrt{\chi^2/{\rm dof}}$ where it exceeds $1$.}
\label{tab:eta}
\begin{ruledtabular}
\begin{tabular}{ccccl}
$\mu$ & $T$ & $T/\Tc$ & $\eta_{\rm eff}$ & Note \\
\hline
3 & 0.78 & 0.82 & 0.13(5) & 2--3 seeds per $L$ \\
3 & 0.83 & 0.87 & 0.10(3) & 2--3 seeds per $L$ \\
3 & 0.88 & 0.93 & 0.28(4) & 2--3 seeds per $L$ \\
5 & 0.86 & 0.82 & 0.13(3) & 2--3 seeds per $L$ \\
5 & 0.93 & 0.89 & 0.30(3) & 2--3 seeds per $L$ \\
5 & 1.00 & 0.95 & 0.37(3) & 3 seeds, $L\le64$ \\
10 & 1.04 & 0.91 & 0.37(2) & two runs at $L=96$ \\
10 & 1.08 & 0.95 & 0.39(4) & two runs at $L=96$ \\
\end{tabular}
\end{ruledtabular}
\end{table}

\paragraph*{No $Z_6$ critical phase.} At $\mu=10$ and $T/\Tc=0.91$ and $0.95$ we find $\langle\cos6\theta\rangle=0.1$--$0.23$ and $\langle\cos3\theta\rangle=0.33$--$0.62$, neither decreasing from $L=24$ to $96$ [Fig.~\ref{fig:eta}(c)]. In a $Z_6$-symmetric critical phase $\langle\cos6\theta\rangle$ would vanish roughly as $L^{-5}$. The spins in the window are therefore locked to the $Z_3$ directions.

\begin{figure*}[t]
\includegraphics[width=\textwidth]{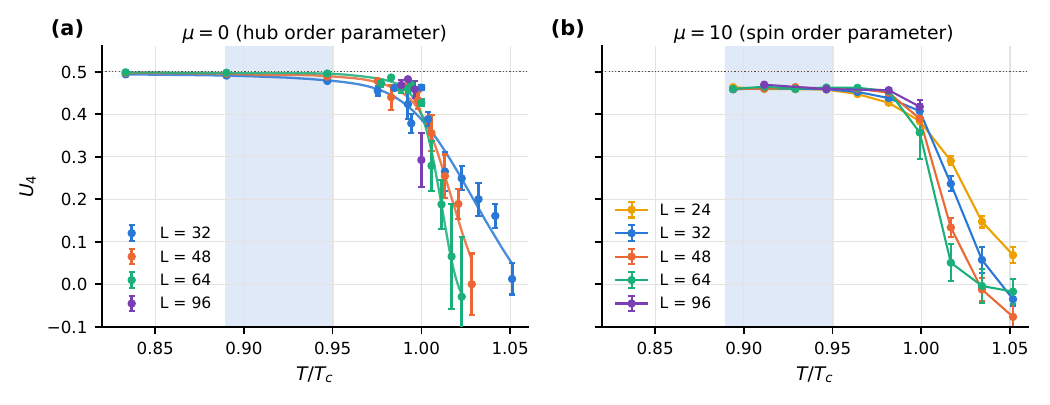}
\caption{The pre-transitional window is about six times wider at $\mu=10$ than at $\mu=0$. (a)~$\mu=0$ (hub order parameter): $U_4$ approaches $0.5$ already at $T/\Tc\approx0.9$. Lines: multiple-histogram reweighting; symbols: the simulated temperatures, with jackknife errors. (b)~$\mu=10$ (spin order parameter, simulated temperatures only): $U_4\approx0.46$ for all sizes up to $L=96$ across $T/\Tc=0.89$--$0.95$ (shaded). In both panels, runs at the same $(\mu,T,L)$, including the two-state reruns of Appendix~\ref{app:impl}, are combined, with errors inflated by their scatter; at $L=64$, $T=1.14$ the two runs give $0.24(5)$ and $0.39(2)$.}
\label{fig:window}
\end{figure*}

\paragraph*{The difference from $\mu=0$ is the width of the window.} Figure~\ref{fig:window} compares the two cases on a common $T/\Tc$ axis. At $\mu=10$, $U_4$ is $0.455$--$0.465$ for all $L=24$--$96$ over $T/\Tc=0.89$--$0.95$, and $\eta_{\rm eff}\approx0.37$--$0.41$ persists over $\Delta T/\Tc\approx0.06$, compared with $0.01$ at $\mu=0$. The window does not narrow up to $L=96$. We can therefore state that for $L\le96$ the large-$\mu$ transition does not show ordinary Potts finite-size behavior. On the other hand, the slope with which $U_4$ falls just above $\Tc$ grows as $L^{1.2-1.3}$, close to the Potts $1/\nu=1.2$, so the asymptotic character remains open. A strictly two-state rerun at $L=48$ and $64$ reproduces the crossing $\Tc=1.141$ (Appendix~\ref{app:impl}); the $L=96$ value at $T=1.14$, $U_4=0.418(9)$, lies above both, so the crossing may still shift slightly upward for larger $L$.

\begin{figure*}[t]
\includegraphics[width=\textwidth]{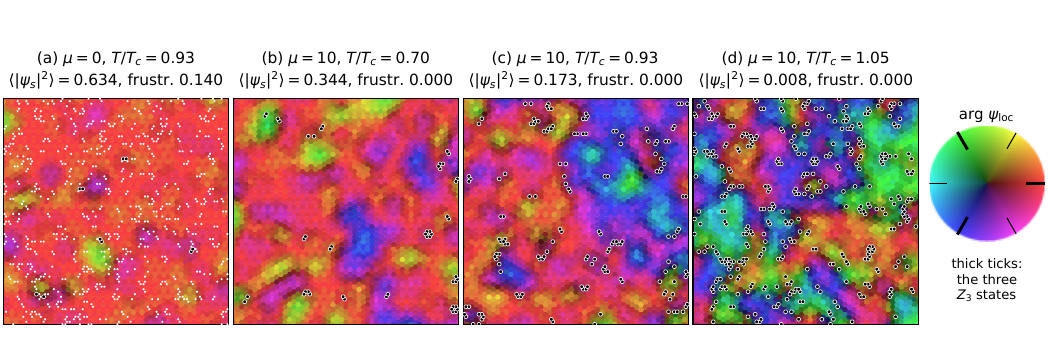}
\caption{In the window the phase rotates smoothly between $Z_3$ domains instead of locking to one. Real-space view ($D=1$, $L=48$, windows of $26\times26$ lattice units; single configurations after $10^5$ sweeps from a random start). Colors as in Fig.~\ref{fig:vortex}; thick ticks on the wheel mark the three $Z_3$ states selected by the field. Black dots: defect triangles; white dots: frustrated triangles. $\langle|\psi_s|^2\rangle$ is the time average over the second half of each run. (a)~$\mu=0$, $T=0.49$. (b)--(d)~$\mu=10$ at $T=0.80$, $1.06$, and $1.20$.}
\label{fig:winsnap}
\end{figure*}

Figure~\ref{fig:winsnap} shows what the window looks like in real space, using the local phase of Fig.~\ref{fig:vortex}; in a field the three states favored by $D$ appear as red, green, and blue. At $\mu=0$ just below $\Tc$ the spins form a single $Z_3$ domain with small fluctuations, although $14\%$ of the triangles are frustrated (white pairs). At $\mu=10$ there are no frustrated triangles in any of the snapshots, yet at the same $T/\Tc$ the phase wanders over the whole window. Large red and blue regions are joined by smooth rotations through the intermediate, unfavored state (magenta) rather than by sharp walls, and $\langle|\psi_s|^2\rangle=0.17$ is far from both the ordered and the disordered value. Deeper in the ordered phase ($T/\Tc=0.70$) the phase is again pinned near one $Z_3$ direction, and above $\Tc$ all three directions appear in domains a few lattice spacings wide. Starting from the ordered crystal instead of a random configuration gives the same $\langle|\psi_s|^2\rangle$ [$0.178(5)$ versus $0.173(5)$ after $10^5$ sweeps].

\subsection{\texorpdfstring{Interpretation: a long crossover toward $Z_3$ order}{Interpretation: a long crossover toward Z3 order}}

If the window is described by a Gaussian (height) theory with spin exponent $\eta$, the operator $e^{ip\theta}$ has scaling dimension $p^2\eta/2$~\cite{Jose1977,Nienhuis1987}. The $Z_3$ anisotropy $\cos3\theta$ then has dimension $9\eta/2$ and is relevant for $\eta<4/9$; vortices (height dislocations, here frustrated triangles) have dimension $1/(2\eta)$, which is $9/8<2$ and hence also relevant at $\eta=4/9$. With both perturbations relevant there is no stable critical phase, and the flow must eventually reach the $Z_3$-ordered phase or the Potts transition. The effective $\eta=0.37$--$0.41$ at $\mu=10$ lies close to the locking value $4/9$ and above the Potts value $4/15$, consistent with a system that lingers near a point where both perturbations are nearly marginal. Since the vortex fugacity decreases as $e^{-\beta\mu}$, the crossover length should grow rapidly with $\mu$. The reason the anisotropy is nearly marginal is suggested by the reduced field. The $\sqrt3\times\sqrt3$ locking of the manifold becomes marginal at $H_{\rm KT}\approx0.27$--$0.31$ (Sec.~\ref{sec:rgline}), and raising $\Tc$ at fixed $D$ lowers the reduced field at the transition, $H=D/(2\Tc)$, from $0.95$ at $\mu=0$ to $0.44$ at $\mu=10$. The large-$\mu$ transition therefore takes place much closer to the locking point, where the smooth rotations between $Z_3$ states seen in Fig.~\ref{fig:winsnap}(c) cost little.

If this picture is correct, the boundary $\mu_c$ between the two regimes is a crossover scale rather than a sharp multicritical point. The present data only bracket it, $2\lesssim\mu_c\lesssim3$: $\mu=2$ shows long-range order and $\mu=3$ a power-law window. Seed-to-seed scatter exceeded autocorrelation errors by up to a factor of two ($\chi^2/{\rm dof}\le4$). The $\mu=10$ values of $\eta$ rest on one long run per size, cross-checked by independent two-state runs at $L=48$--$96$, and the uncertainty of $\Tc$ ($\pm0.02$--$0.03$ for $\mu=2$--$5$) blurs judgments close to $\Tc$.

\section{Discussion}
\label{sec:disc}

\paragraph*{Energy scales versus universality.} What does \emph{not} change under annealing is as informative as what does. The zero-field state remains critical only at $T=0$, and the field-induced order still melts through a continuous three-state Potts transition. This contrasts with the elastic TAFM~\cite{ChenKardar1986,Gu1996,Shokef2011}, where coupling to continuous displacements produces a striped state through a strongly first-order transition. Discrete bond selection relieves the frustration energetically without introducing a new broken symmetry, so it changes energy scales but not universality. Compared with dynamical triangulations~\cite{WeigelJohnston2007,Johnston1994}, our lattice stays rigid and planar, which allows a bond-for-bond comparison with the fixed-bond TAFM and an exact evaluation of the defect costs. In Coulomb-gas language, the matching enters the spin physics through two bare parameters only: the fugacity of a free vortex, which it squares, and a possible correction to the stiffness from the hexagon-loop term of Sec.~\ref{sec:mech}.

\paragraph*{Range of validity.} The results rest on different kinds of evidence. The ground-state equivalence, the defect costs of Table~\ref{tab:mech}, and the infinite-temperature values are exact. The doubling holds for isolated defects; adjacent pairs cost only $1.5$ times as much at small $\mu$, and the identification of free vortices with isolated defects is supported by the vortex count of Fig.~\ref{fig:vortex} and the collapse of Fig.~\ref{fig:xi}(c), not proven. The zero-field activation energies rest on $L\le32$ and $T\ge0.34$; the annealed correlation length reaches $L/2$ below $T\approx0.4$, and the TAFM comparison curve comes from a single seed. The Potts character of the $D=1$ transition at $\mu=0$ is established with Binder crossings and exponents for $L\le96$. For $\mu=2$, $3$, and $5$ the transition temperatures are approximate ($\pm0.02$--$0.03$) and come from the spin order parameter. The power-law window at $\mu\ge3$ is seen for $L\le96$, its $\mu=10$ exponents rest on one long run per size with independent two-state runs at the largest sizes, and these sizes do not decide whether it is a crossover, as we argue. The small-field transition line is a prediction: it uses an interpolated TAFM critical line and fitted defect densities, it is tested only at $D=1$, and it neglects the hexagon-loop term, which we have argued for but not measured. Finally, all results assume that the bond distortions equilibrate with the spins; for distortions frozen at a higher structural transition the quenched limit of Sec.~\ref{sec:picture} applies instead.

\paragraph*{Open questions and extensions.} A direct test of the small-field line at $D\lesssim0.3$ requires a transfer-matrix treatment of the manifold with defects. At large $\mu$ it remains open whether the power-law window is a genuine intermediate phase or a long crossover toward $Z_3$ order, whether the asymptotic transition is Potts or KT-like, and where the $\mu\to\infty$ transition temperature lies relative to the fixed dice lattice. Simulations with finer temperature spacing and $L\ge128$ near $\Tc(\mu=10)$, and a Coulomb gas with two coupled height fields for the spins and the matching, would settle these points. A natural extension restores a third spin state with its own cost $D'$. Such a state has no equal-spin neighbors and acts as an annealed vacancy that relieves frustration locally. The ground-state argument of Sec.~\ref{sec:exact} carries over unchanged: the sites not in the cost-free state still number at least $N_{\rm site}/3$, with equality only for the rhombile crystal. For $D'\neq D$ the $T=0$ physics is therefore that of the present model, whereas on the line $D'=D$ every hub may carry either penalized state independently, which restores a residual entropy $(\ln2)/3$ per site. Annealed vacancies might also induce three-sublattice order in zero field, as selective quenched dilution does in the fixed-bond TAFM~\cite{KayaBerker2000}.

\paragraph*{Experimental relevance.} Materials in which bond distortions organize as honeycomb dimers coupled to triangular Ising degrees of freedom~\cite{LnCd3P3}, and artificial or colloidal Ising systems with switchable couplings~\cite{Han2008}, are natural places to look for the enhanced ordering predicted here, provided the distortions remain mobile near the ordering temperature. In such systems $\mu/J$ compares the elastic cost of an undistorted triangle with the magnetic exchange. A lattice that strongly prefers complete dimerization corresponds to large $\mu$, where we find the highest ordering temperatures and an extended window of power-law spin correlations below $\Tc$. A measurable signature that separates this mechanism from simply stronger exchange is the persistence of the ground-state susceptibility $\chi_0/T$ together with a raised ordering temperature.

\section{Conclusions}
\label{sec:concl}

Letting the triangular Ising antiferromagnet choose its frustrated bonds thermally leaves its ground states, stiffness, symmetry, and universality unchanged, and doubles the cost of its free vortices, while neutral clusters of defects remain cheaper. The annealed model is therefore a TAFM with a squared free-vortex fugacity. Its correlation length grows as $e^{2/T}$ but is the same function of the density of isolated defects as in the TAFM, and its field-induced Potts transition occurs at a higher temperature, by an amount that follows from the TAFM critical line without adjustable parameters and is predicted to persist down to weak fields. The new excitation of the model, a confined pair of frustrated triangles, is abundant but invisible to the spins: it carries half of the heat capacity at the transition but does not alter the susceptibility or field response of the ground-state manifold. Suppressing it raises the ordering temperature further and stretches the approach to $Z_3$ order into a window of power-law correlations. Discrete, constrained bond selection is thus a way to tune the energy scales of a frustrated magnet while preserving its universality.

\begin{acknowledgments}
This research was supported by the National Research Foundation (NRF) of Korea funded by the Korean Government (\mbox{NRF-2023R1A2C1006050}) and by the National Research Foundation of Korea (Grant No.~\mbox{RS-2026-25570949}). The simulation and analysis codes and parts of the manuscript text were prepared with the assistance of an AI model (Claude, Anthropic); the authors checked all results and take full responsibility for the content.
\end{acknowledgments}

\section*{Data availability}
The data and code that support the findings of this article are openly available in the repository annealed-bond-TAFM~\cite{RepoRL}, which contains the scripts that reproduce every figure from the included data.

\appendix
\section{Monte Carlo moves}
\label{app:alg}

One sweep consists of $N_{\rm site}$ spin attempts, $N_{\rm bond}$ matching attempts, and $N_{\rm site}$ hexagon attempts, all accepted with probability $\min(1,e^{-\beta\Delta E})$.
\begin{enumerate}
\item \emph{Spin flip.} A random spin is flipped; only the active $\delta$ costs and the $D$ term change.
\item \emph{Dimer toggle} (half of the matching attempts). A bond $k$ is chosen. If its two triangles are paired with each other they are unpaired ($\Delta E=\delta_k+2\mu$); if both are frustrated they are paired ($\Delta E=-\delta_k-2\mu$).
\item \emph{Slide} (the other half). If a frustrated triangle $t$ has a neighbor $u$ paired with $w$, $u$ is re-paired with $t$ and $w$ becomes frustrated ($\Delta E=\delta_{uw}-\delta_{tu}$). The number of frustrated triangles is conserved.
\item \emph{Hexagon flip.} If alternate bonds around a site $v$ are switched off, the other three are switched off instead, and the spin of $v$ is flipped with probability $1/2$ in the same move.
\end{enumerate}
In the absence of frustrated triangles the tilings of the torus split into flux sectors; dimer toggles and slides connect them, but sector changes may become slow at large $\mu$.

\section{Equilibration}
\label{app:equil}

We used only runs that satisfy all of the following: (i)~remaining run length $29$--$560$ times the integrated autocorrelation time of the order parameter, which reaches $2.5\times10^4$ sweeps; (ii)~difference between the two halves of a run within $\pm2.3\sigma$; (iii)~agreement of ordered and random starts where tested ($\mu=0$, $L=64$; $\mu=5$); (iv)~temperature spacing smaller than the width of the energy distribution for reweighting (the TAFM at $L=128$ was excluded on this ground). Parallel-tempering data for $L\ge48$ failed these tests and were discarded. Seed-to-seed scatter exceeded autocorrelation errors by up to a factor of two ($\chi^2/{\rm dof}\le4$); where several seeds exist, errors were inflated accordingly, and single-seed results are marked. A point at $L=96$ ($5\times10^5$ sweeps) costs about $4$--$5$ CPU hours.

\section{Ising implementation}
\label{app:impl}

The production code descends from a three-state Potts program, and the Ising limit was imposed by giving the third state an energy cost of $10$ per site. Moving a site into that state lowers the bond energy by at most $6$ and the field term by at most $D$, so it costs at least $10-6-D\ge3$, and typically $8$--$9$ because a site rarely has more than one equal-spin active bond. Its measured density stays below $5\times10^{-4}$ per site at $\mu=10$ near $\Tc$ and below $10^{-6}$ at $\mu=0$. To verify that this has no effect on the results, we reran points of the production data set with a strictly two-state code that differs only in the spin moves (single flips, and in the hexagon move a flip with probability $1/2$), with the same run lengths ($5\times10^5$--$1.1\times10^6$ sweeps, of which $10^5$ are discarded) and jackknife errors over eight time blocks (Table~\ref{tab:impl}). The points include $\mu=10$ near $\Tc$, where third-state sites are most common and outnumber frustrated triangles, and $L$ up to $96$. The Binder cumulant, the spin order parameter and the energy agree within two combined standard deviations at twelve of the thirteen points; the energy of the Potts implementation is compared after subtracting the third-state penalty, $10\,n_3$, which accounts for its raw excess of about $0.001$ per triangle at $\mu=10$. The exception, $\mu=10$, $T=1.14$, $L=64$, deviates by about $3\sigma$ in all three quantities; there the single-seed Potts run gave $U_4=0.24(5)$, below both neighboring sizes, while the two-state run gives $0.39(2)$, in line with $L=48$. With the two-state data the $L=48/64$ Binder crossing at $\mu=10$ is $T=1.141$, the value quoted in the main text. The two codes also give the same $T=\infty$ frustrated fraction, $0.3996(1)$.

\begin{table}[htb]
\squeezetable
\caption{Production (Potts, third state penalized) versus strictly two-state (Ising) code at $D=1$: spin-order Binder cumulant $U_4$ and the deviation $z$ of $U_4$, $\psi_s^2$ and the energy (Potts energy without the penalty) in units of the combined jackknife error. Last column: third-state density per site in the Potts runs, in units of $10^{-4}$.}
\label{tab:impl}
\begin{ruledtabular}
\begin{tabular}{ccccccc}
$\mu$ & $T$ & $L$ & $U_4$ Ising & $U_4$ Potts & $z(U_4,\psi_s^2,E)$ & $10^4n_3$ \\
\hline
0 & 0.524 & 64 & 0.459(8) & 0.477(7) & $-1.6,-1.2,+1.1$ & $<\!10^{-3}$ \\
0 & 0.524 & 96 & 0.486(1) & 0.424(40) & $+1.6,+0.9,-0.4$ & $<\!10^{-3}$ \\
0 & 0.528 & 96 & 0.294(86) & 0.320(81) & $-0.2,-0.3,+0.4$ & $<\!10^{-3}$ \\
10 & 1.04 & 96 & 0.471(2) & 0.462(5) & $+1.7,+0.6,-0.4$ & 1.4 \\
10 & 1.08 & 96 & 0.460(3) & 0.455(8) & $+0.6,+1.7,-0.1$ & 2.1 \\
10 & 1.10 & 48 & 0.460(1) & 0.456(5) & $+0.8,-0.1,+0.8$ & 2.5 \\
10 & 1.10 & 64 & 0.463(3) & 0.461(4) & $+0.3,-0.4,-1.1$ & 2.5 \\
10 & 1.12 & 48 & 0.451(2) & 0.450(4) & $+0.3,-0.9,+0.4$ & 3.0 \\
10 & 1.12 & 64 & 0.455(3) & 0.455(3) & $0.0,+0.4,-1.9$ & 3.0 \\
10 & 1.14 & 48 & 0.388(9) & 0.391(7) & $-0.3,0.0,-1.0$ & 3.5 \\
10 & 1.14 & 64 & 0.391(22) & 0.238(42) & $+3.2,+3.1,-3.5$ & 3.5 \\
10 & 1.16 & 48 & 0.129(35) & 0.137(30) & $-0.2,+0.6,-0.6$ & 4.3 \\
10 & 1.16 & 64 & 0.075(42) & $-0.026(76)$ & $+1.2,+1.3,-0.8$ & 4.3 \\
\end{tabular}
\end{ruledtabular}
\end{table}

The residual entropy of Table~\ref{tab:exact} was obtained by thermodynamic integration with the two-state code ($L=12$, $D=0$, starting from $s(\infty)/\Ntri=\tfrac12\ln2+0.582$), which gives $S(T{=}0.06)/\Ntri=0.1613$. The same integration in the Potts implementation, starting from its own $\beta=0$ entropy, had given $0.150$. The third state does not freeze out until $T\lesssim1.5$ (the two energies differ by $0.10$ per triangle at $T=2.7$ and $0.02$ at $T=1.7$, but by less than $6\times10^{-4}$ for $T\le0.55$); the shortfall of the Potts route is most likely an integration error from this steep energy change on a coarse temperature grid.

\bibliography{refs}

\end{document}